\documentclass[11pt,nofootinbib,floatfix]{revtex4}
\usepackage{mathrsfs}
\usepackage{graphicx}
\usepackage{amsmath}
\usepackage{amsfonts}
\usepackage{amssymb}
\usepackage{color}
\usepackage{hyperref}
\usepackage{subcaption}
\usepackage{ragged2e}

\usepackage{epsfig}
\usepackage{CJK}
\usepackage{eepic}
\usepackage{bbm}
\usepackage{dcolumn}
\usepackage{bm}
\usepackage{multirow}

\usepackage{tikz}
\usetikzlibrary{graphs}
\usepackage{minipage-marginpar}

\newcommand{\omits}[1]{}

\def\bc{\begin{center}}

\def\ec{\end{center}}

\definecolor{dyellow}{rgb}{1.,0.8,.0}
\definecolor{myblue}{rgb}{.1,.1,.7}
\definecolor{dcyan}{rgb}{.0,.6,.6}
\definecolor{cyan}{rgb}{0.4,1.0,1.0}
\definecolor{dmagenta}{rgb}{0.6,0.0,0.6}
\definecolor{brown}{rgb}{0.6,0.2,0.}
\definecolor{darkblue}{rgb}{.0,.0,0.5}
\definecolor{darkred}{rgb}{0.75,0.0,0.0}
\definecolor{orange}{rgb}{1.,.6,.0}
\definecolor{dorange}{rgb}{0.8,.4,.0}
\definecolor{green}{rgb}{0.0,1.0,0.0}
\definecolor{darkgreen}{rgb}{0.0,0.6,0.0}
\definecolor{purple}{rgb}{.4,.0,.4}
\definecolor{lightgrey}{rgb}{0.7, 0.7, 0.7}
\definecolor{grey}{rgb}{0.4, 0.4, 0.4}

\def\be{\begin{equation}}
\def\ee{\end{equation}}
\def\bea{\begin{eqnarray}}
\def\eea{\end{eqnarray}}

\def\>{\rangle} 
\def\<{\langle} 

\newcommand{\cG}{\mathcal G}
\newcommand{\cR}{\mathcal R}

\hypersetup{
    colorlinks=true,
    linkcolor=blue,
    citecolor=red,
    urlcolor=black
}

\begin{document}


\title{Holographic entanglement entropy and mutual information in hydrodynamic flows: sound-mode oscillations and dumb holes}

\author{Yu-Ye Cheng$^{1}$} \email{chengyy53@mail2.sysu.edu.cn}
\author{Ruo-Han Wang$^{1}$} \email{wangrh67@mail2.sysu.edu.cn}
\author{Jia-Rui Sun$^{1}$} \email{sunjiarui@sysu.edu.cn}

\affiliation{${}^1$School of Physics and Astronomy, Sun Yat-Sen University, Guangzhou 510275, China}



\begin{abstract}
We study holographic entanglement in slowly varying flows of a four-dimensional strongly coupled plasma within the fluid/gravity duality. The apparent $1/\epsilon_{\rm uv}$ divergence in the first order gradient correction to holographic entanglement entropy is shown to be a regulator artifact, with its diffeomorphism generated boundary term canceled by the corresponding shift under a consistent cutoff transformation from Eddington-Finkelstein  to Fefferman-Graham coordinates.
For the sound mode, we calculate the entanglement entropy of a strip of finite-width and the mutual information between two strips. The entanglement-entropy perturbation inherits the oscillation frequency and damping rate of the sound mode. For two strips sampling different sound wave phases, the connected/disconnected transition shifts of entanglement wedge repeatedly.
Moreover, we also study stationary transonic flow: varying the transverse geometry reduces the hydrodynamics to a nozzle equation and yields an explicit double throat solution with a dumb hole and associated acoustic Hawking temperature. For a narrow strip, the gradient correction to the entanglement entropy is controlled by the shear at the acoustic horizon, while its ratio to the leading thermal correction is proportional to the ratio of the acoustic Hawking temperature to the Hawking temperature, $T_{\rm ac}/T_{\rm H}$. 
This work demonstrates that the entanglement entropy can serve as a probe of both viscous transport and acoustic-horizon structure in slowly varying plasma flows.
\end{abstract}


\maketitle
\newpage
\tableofcontents
\newpage

\section{Introduction}

Hydrodynamics provides an effective description of long wavelength dynamics whenever microscopic relaxation scales are well separated from macroscopic variations, regardless of whether the underlying interactions are weak or strong. At strong coupling, gauge/gravity duality maps thermal states of large $N$ quantum field theories to asymptotically AdS black branes~\cite{maldacenaLargeLimitSuperconformal1998}. Low frequency perturbations of these black branes reproduce the shear diffusion and sound modes of the boundary theory, while horizon absorption also yields the universal ratio between shear viscosity and entropy density to be $\eta/s=1/(4\pi)$ in an Einstein gravity dual, directly relating dissipative transport to horizon dynamics~\cite{policastroShearViscosityStrongly2001,kovtunViscosityStronglyInteracting2005,kovtunQuasinormalModesHolography2005}.

The fluid/gravity duality extends this map to nonlinear and slowly varying flows. Starting from a uniformly boosted AdS black brane with constant temperature $T$ and velocity $u^\mu$, one can promote these parameters to boundary fields $T(x)$ and $u^\mu(x)$ and solve Einstein's equations order by order in derivative expansions~\cite{bhattacharyyaNonlinearFluidDynamics2008a,rangamaniGravityHydrodynamicsLectures2009,bhattacharyyaLocalFluidDynamical2008,bhattacharyyaConformalNonlinearFluid2008,loganayagamEntropyCurrentConformal2008,haackNonlinearViscousHydrodynamics2008}. The radial constraints impose $\nabla_\mu T^{\mu\nu}=0$, whereas regularity at the future horizon fixes the dissipative transport data entering the constitutive relation, including the structures of second order conformal hydrodynamics~\cite{baierRelativisticViscousHydrodynamics2008,erdmengerFluidDynamicsRcharged2009,betziosQuasinormalModesStrongly2018,finazzoHydrodynamicTransportCoefficients2015}. In addition, this duality is further supported by the correspondence between bulk Einstein's equation and incompressible Navier-Stokes equation of the fluid near the black hole horizon~\cite{Bhattacharyya:2008kq,Bredberg:2011jq,Compere:2011dx}. Moreover, the hydrodynamic expansions can be carried out in higher derivative gravity, where curvature squared couplings deform the constitutive relations and shift $\eta/s$ away from $1/(4\pi)$~\cite{Brigante:2008gz,Brigante:2007nu,caiShearViscosityGaussBonnet2009}. For nonconformal branes, the transport coefficients additionally contain bulk viscosity. After dimensional reduction, a useful class of nonconformal brane backgrounds is described by Chamblin--Reall gravity, which furnishes an analytically tractable platform for the fluid/gravity duality~\cite{chamblinDynamicDilatonicDomain1999,gubserThermodynamicsBulkViscosity2008,wuCompactifiedAdSBlack2022}. 

On the other hand, inhomogeneous transonic flows can trap phonons. Such flows can develop acoustic horizons, across which phonon perturbations experience an effective black hole geometry and exhibit Hawking-like emission with a temperature controlled by the near horizon velocity gradient~\cite{unruhExperimentalBlackHole1981a,barceloAnalogueGravity2005a}. The fluid/gravity duality provides a framework to connect acoustic black holes formed in fluid with black holes in the bulk asymptotically AdS spacetime. It is shown that for holographic fluids residing on an arbitrary cutoff surface, the acoustic Hawking temperature (Hawking-like temperature) and phonon scattering in acoustic black holes are directly related to the Hawking temperature and the sound channel quasinormal modes of the bulk black brane, and acoustic observables can indeed encode information about the dual black brane dynamics~\cite{geHolographicInterpretationAcoustic2015a,yuNoteAcousticBlack2019a}. For other related works on acoustic black hole and holography, see, for example~\cite{Das:2010mk,chengIslandAcousticBlack2026}.

The fluid/gravity duality connects boundary hydrodynamic fields and the long wavelength bulk geometry. However, local coarse grained observables such as the stress tensor and entropy current do not specify how information is distributed over a finite region. The Ryu--Takayanagi (RT) and Hubeny--Rangamani--Takayanagi (HRT) prescriptions identify holographic entanglement entropy (HEE) with the area of a bulk extremal surface anchored on the entangling surface \cite{ryuHolographicDerivationEntanglement2006b,hubenyCovariantHolographicEntanglement2007a,lewkowyczGeneralizedGravitationalEntropy2013a}, and can therefore be used to compute information measures. 
For low-energy perturbations, the entanglement first law leads to an entanglement thermodynamic relation with an effective temperature set by the inverse subsystem size~\cite{bhattacharyaThermodynamicalPropertyEntanglement2013,blancoRelativeEntropyHolography2013a,He:2014lfa}, which has been shown to be equivalent to the bulk linearized gravitational field equations~\cite{Lashkari:2013koa,Nozaki:2013vta,Haehl:2017sot,Faulkner:2013ica}, and this relation has recently been extended to the case of timelike entanglement entropy~\cite{Li:2025tud,Xiao:2026nvu}. Moreover, for the linearized perturbation of the HEE, it can retain the orientation, sign, and phase of a hydrodynamic fluctuation. Many studies have already considered these information theoretic quantities within gravitational theories that admit a dual fluid description. For example, direct calculations for uniformly boosted states~\cite{ali-akbariAnalyticHTEEMoving2026,esrafilianVelocityDependenceHolographic2026} and sound-mode perturbations in $d=2,3,4$ further revealed a strong velocity dependence of HEE and a velocity driven transition of holographic mutual information~\cite{bhattacharyaHolographicEntanglementEntropy2023a}, indicating sensitivity to hydrodynamic flow data. Besides, 
the holographic subregion complexity offers a complementary probe of the information structure of finite spatial regions~\cite{alishahihaHolographicComplexity2015,ben-amiVolumesSubregionsHolography2016}. In moving strongly coupled plasmas, it exhibits a strong dependence on the fluid velocity, with a $\gamma^2$ enhancement in the ultra-relativistic limit~\cite{gokiHolographicSubregionComplexity2025}.

In this work, we focus on the effects of gradient corrections arising from the fluid/gravity duality on the HEE and mutual information. Before presenting our results, we clarify the special $1/\epsilon_{\rm uv}$ divergence induced by gradient terms in~\cite{bhattacharyaHolographicEntanglementEntropy2023a}. In $d=3$ dimensions, this divergence is removed by the on-shell condition, while it persists generically in higher dimensions. We show that it originates from neglecting the transformation of the ultraviolet (UV) cutoff under the coordinate transformation between Fefferman-Graham (FG) and Eddington-Finkelstein (EF) coordinates. This is closely related to the cutoff covariance of HEE discussed in~\cite{sorceHolographicEntanglementEntropy2019}, which emphasizes that a radial cutoff must be transformed consistently under changes of coordinates. Related discussions of perturbative extremal surfaces, holographic renormalization, and UV divergences can be found in~\cite{ghoshInhomogeneousJacobiEquation2018a,taylorRenormalizedEntanglementEntropy2016,marolfStateDependentDivergencesEntanglement2016,obannonFirstLawEntanglement2017a}. We then investigate the finite width entanglement entropy for fluid/gravity dual solutions in the sound mode case and find that its perturbation inherits the sound-mode oscillation frequency and damping rate. This allows us to further discuss how mutual information is affected by sound mode oscillations. One intriguing observation is that the critical separation for the connected--disconnected transition oscillates in response to the sound mode. Consequently, the mutual information between the two strips can exhibit multiple phase transitions as their separation is varied.

Furthermore, the entanglement entropy of small strips in an inhomogeneous background flow is also calculated in the bulk dual of the dumb hole geometry. At the acoustic horizon, the entanglement entropy perturbation sourced by gradient terms is proportional to the acoustic Hawking temperature. The ratio between the entanglement entropy perturbations from the gradient terms and thermal terms is proportional to the ratio of the acoustic Hawking temperature to the local black brane temperature. This relation also follows from the entanglement first law.

The structure of the paper is as follows. In Section \ref{sec:general}, we discuss the expansion of the metric and the subtraction of the divergent term in the first order variation of the area functional. In Section \ref{sec:soundmode}, we study the HEE in the sound-mode background, and discuss the mutual information phase transition. In Section \ref{sec:dumbhole}, we construct the dumb hole model in the fluid/gravity duality, and calculate the entanglement entropy of small strips. Finally, we conclude with a discussion of our results and future directions in Section \ref{sec:conclusion}.

\section{General procedure}
\label{sec:general}

\subsection{Hydrodynamic and amplitude expansions}
\label{sec:1.1}

We begin by expanding the bulk metric. In the regime of interest, two independent perturbative expansions are involved: an amplitude expansion in $\varepsilon$ and a hydrodynamic derivative expansion in $\partial/T$. The fluid/gravity duality requires the low frequency, long wavelength regime,
\begin{equation}
\frac{\partial}{T}\ll 1,    
\end{equation}
while the perturbative calculation of the entanglement entropy requires the amplitude of the metric perturbation to be small. We therefore organize the metric as a simultaneous expansion in $\varepsilon$ and $\partial/T$,
\begin{align}
    g_{\mu\nu} &=g_{(0)\mu\nu}+\varepsilon g_{(1)\mu\nu}+\mathcal{O}(\varepsilon^2)
    \cr
    &=g_{(0)\mu\nu}+\varepsilon\left[g_{(1)\mu\nu}^{[0]}+g_{(1)\mu\nu}^{[1]}\left(\frac{\partial}{T}\right)\right]+\mathcal{O}\!\left(\varepsilon\frac{\partial^2}{T^2},\varepsilon^2\right).
\end{align}
Here $g_{(0)\mu\nu}$ denotes the homogeneous reference black brane geometry. For the sound mode calculation, the reference state is the static black brane, whereas for the dumb hole calculation it is the locally uniform boosted black brane. The quantities $g_{(1)\mu\nu}^{[0]}$ and $g_{(1)\mu\nu}^{[1]}$ denote the ideal fluid and first derivative contributions respectively, to the linear perturbation $g_{(1)\mu\nu}$ about this reference geometry. For the sound mode, $\omega/T=\mathcal{O}(k/T)$, so every boundary derivative introduces an additional factor of order $k/T$. Throughout, we reserve $\epsilon_{\rm uv}$ for the UV cutoff. We work in $d=4$ boundary dimensions, although the construction can in principle be generalized to higher dimensions. We use coordinates $(z,x,t,y_1,y_2)$ in ingoing EF coordinates and $(\rho,X,T,Y_1,Y_2)$ in FG coordinates. 

The HEE of a boundary subregion $A$ is determined by the area of the bulk extremal surface $\Sigma$ anchored on the entangling surface $\partial A$. Denoting the induced metric on $\Sigma$ by $h_{ab}$, the area functional is
\begin{equation}
\mathcal{A}(\Sigma)=\int_{\Sigma} d^{d-1}\xi\,\sqrt{h},
\end{equation}
where
\begin{equation}
h_{ab}=\frac{\partial x^\mu}{\partial \xi^a}\frac{\partial x^\nu}{\partial \xi^b}g_{\mu\nu}=e_a^\mu e_b^\nu g_{\mu\nu},
\end{equation}
with $\xi^a$ intrinsic coordinates on $\Sigma$ and $e_a^\mu=\partial x^\mu/\partial \xi^a$ is the vielbein.

For a small perturbation of the bulk geometry, the entanglement entropy admits the expansion
\begin{equation}
S_A=S_{(0)}+\varepsilon\,S_{(1)}+\mathcal{O}(\varepsilon^2).
\end{equation}
Because the reference surface $\Sigma_{(0)}$ is extremal, the first order variation of its embedding does not contribute to the bulk part of the area variation. At a finite radial cutoff, however, the embedding variation may generate a boundary contribution. This point becomes important when comparing EF and FG coordinates, because the fluid/gravity coordinate transformation shifts the coordinate location of the radial cutoff at first order in the derivative expansion.

The leading order HEE is
\begin{equation}
S_{(0)}=\frac{\mathcal{A}(\Sigma_{(0)})}{4G_5}.
\end{equation}
For a static reference geometry, $\Sigma_{(0)}$ reduces to the usual RT surface on a constant-time slice. For a nonzero background boost, by contrast, $\Sigma_{(0)}$ is a covariant HRT surface and generally develops a nontrivial profile in the bulk time direction. In the sound mode calculation considered below, the reference fluid is static, whereas in the dumb hole calculation it has a locally uniform background velocity. Both cases can be treated using the same first order variational formula. Evaluating the metric perturbation on the reference extremal surface gives
\begin{equation}
 S_{(1)}=\frac{1}{8G_5}\int_{\Sigma_{(0)}}d^{d-1}\xi\,\sqrt{h_{(0)}}\,h^{ab}_{(0)} h_{(1)ab},
\end{equation}
where $h_{(0)ab}$ denotes the background term and $h_{(1)ab}$ denotes the perturbation term. The role of the cutoff-dependent boundary term will be discussed in the following subsection.

\subsection{Gauge dependence and cancellation of cutoff divergences}
\label{sec:1.2}

When the entanglement entropy is compared in different radial gauges, one must distinguish a genuine perturbation of the geometry from a change induced purely by a diffeomorphism. This distinction becomes important at a finite cutoff radial surface, since a cutoff surface defined at fixed radial coordinate is itself gauge dependent.

We decompose the first order metric perturbation as
\begin{equation}
 g_{(1)\mu\nu} = \hat{g}_{(1)\mu\nu} + \mathcal{L}_{\chi}g_{(0)\mu\nu},
\label{eq:g1split}
\end{equation}
where $\hat{g}_{(1)\mu\nu}$ is the physical perturbation and $ \mathcal{L}_{\chi}g_{(0)\mu\nu}$ is the pure gauge contribution generated by the infinitesimal diffeomorphism $\chi^\mu$. The embedding of the extremal surface is expanded in the same way,
\begin{equation}
x^\mu = x_{(0)}^\mu + \varepsilon\,  x^\mu_{(1)} + \mathcal{O}(\varepsilon^2),
\qquad
x^\mu_{(1)} = \hat{x}^{\mu}_{(1)} - \chi^\mu .
\label{eq:x1split}
\end{equation}
with $\hat{x}^{\mu}_{(1)}$ the physical displacement and $-\chi^\mu$ the change in its coordinate representation under the same diffeomorphism.

The induced metric expands as
$h_{ab} = h_{(0)ab} + \varepsilon  h_{(1)ab} + \mathcal{O}(\varepsilon^2)$,
where
\begin{align}
 h_{(1)ab}&= \left(g_{(1)\mu\nu}+x^{\lambda}_{(1)}\partial_\lambda g_{(0)\mu\nu} + g_{(0)\lambda\nu}\partial_\mu x_{(1)}^\lambda+g_{(0)\mu\lambda}\partial_\nu x^\lambda_{(1)}\right)e_a^\mu e_b^\nu
\notag\\
&=\left(g_{(1)\mu\nu} + \mathcal{L}_{x_{(1)}}g_{(0)\mu\nu}\right)e_a^\mu e_b^\nu\nonumber\\
&=\left(\hat{g}_{(1)\mu\nu} + \mathcal{L}_{\chi}g_{(0)\mu\nu}+ \mathcal{L}_{  \hat{x}_{(1)}-\chi}\;g_{(0)\mu\nu}\right)e_a^\mu e_b^\nu\nonumber\\
&=\left(\hat{g}_{(1)\mu\nu} + \mathcal{L}_{\hat{x}_{(1)}}g_{(0)\mu\nu}\right)e_a^\mu e_b^\nu .
\label{eq:h1-gauge-cancel}
\end{align}
When the metric and the embedding are transformed consistently, the pure gauge contributions therefore cancel already at the level of the induced metric.

To make the role of the embedding variation explicit, decompose a vector field $v^\mu$ along $\Sigma_{(0)}$ into tangential and normal components, $v^\mu = v^a e_a^\mu + v^i n_i^\mu$. On the reference extremal surface
\begin{equation}
\frac{1}{2} h^{ab}_{(0)} e_a^\mu e_b^\nu \mathcal{L}_{v}g_{(0)\mu\nu}= D_a v^a + K_i v^i ,\qquad K^i = h^{ab}_{(0)}K_{ab}^{i} ,
\label{eq:lieid}
\end{equation}
with $D_a$ the covariant derivative associated with $h_{(0)ab}$ and $K^i$ the trace of the extrinsic curvature in the $i$-th normal direction. Since $\Sigma_{(0)}$ is extremal, $K^i = 0$, and the embedding variation contributes only through the total derivative $D_a v^a$.

Consequently, for a fixed physical entangling surface and a regulator transformed together with the coordinates, the first order variation depends only on the physical perturbation,
\begin{equation}
\mathcal{A}_{(1)}^{\rm phys}=\frac{1}{2} \int_{\Sigma_{(0)}} d^{d-1}\xi\, \sqrt{h_{(0)}}\, h^{ab}_{(0)}\hat{g}_{(1)\mu\nu} e_a^\mu e_b^\nu .
\label{eq:physical-area-variation}
\end{equation}

The situation is different if two gauges are compared while the radial cutoff is held at the same numerical coordinate value. If the compensating displacement
of the surface is omitted,  the pure-gauge part of the metric produces an apparent contribution
\begin{align}
\mathcal{A}_{(1)}^{\chi}&=\frac{1}{2} \int_{\Sigma_{(0)}} d^{d-1}\xi\, \sqrt{h_{(0)}}\, h^{ab}_{(0)} e_a^\mu e_b^\nu \mathcal{L}_{\chi}g_{(0)\mu\nu}\nonumber\\
&=\int_{\Sigma_{(0)}} d^{d-1}\xi\, \sqrt{h_{(0)}}\, D_a\chi^a=\int_{\partial\Sigma_{(0)}} d^{d-2}\xi\, \sqrt{\gamma}\, s_a\chi^a ,
\label{eq:gauge-boundary-term}
\end{align}
with $\gamma$ the induced metric on $\partial\Sigma_{(0)}$ and $s_a$ the outward-pointing unit normal to the boundary within $\Sigma_{(0)}$. This is basically the reason why an additional divergence term in~\cite{bhattacharyaHolographicEntanglementEntropy2023a} appears.
This term is a cutoff-dependent boundary contribution, rather than a new bulk divergence, and it is canceled by $\mathcal{A}_{(1)}^{-\chi}$ arising from the displacement of the cutoff surface.

We evaluate it for a strip in asymptotically AdS$_5$ spacetime. The entangling surface consists of two disconnected boundary components, at $x = x_{\rm L}$ and $x = x_{\rm R}$. The corresponding bulk extremal surface is connected, but has two asymptotic ends, each approaching one component of the entangling surface near the AdS boundary. Near either end, $\xi^a = (\rho,\xi_1,\xi_2)$ with $\rho$ the FG radial coordinate, and
\begin{equation}
h_{(0)\rho\rho} = \frac{1}{\rho^2} + \mathcal{O}(\rho^0), \qquad \sqrt{\gamma} = \frac{1}{\rho^2} + \mathcal{O}(\rho^0), \qquad s^\rho = -\rho + \mathcal{O}(\rho^3), \qquad s_\rho = -\frac{1}{\rho} + \mathcal{O}(\rho),
\label{eq:uv-normal}
\end{equation}
the normal pointing toward decreasing $\rho$, since the UV boundary is at $\rho = \epsilon_{\rm uv}$. This gives the divergence term mentioned in~\cite{bhattacharyaHolographicEntanglementEntropy2023a}.

The first order EF--FG radial transformation which we will use in Eq.~\eqref{eq:nb-transform} is
\begin{equation}
z = \rho - \frac{\theta}{3}\rho^2 + \mathcal{O}(\rho^3,\partial^2), \qquad \theta \equiv \partial_\mu u^\mu ,
\label{eq:ef-fg-radial}
\end{equation}
with $u^\mu$ the fluid velocity. The scalar $\theta$ is the fluid expansion, the first-derivative quantity of the fluid/gravity gradient expansion, and it is
this quantity that controls the radial transformation. 
Eq.~\eqref{eq:ef-fg-radial} implies
\begin{equation}
\chi^\rho = \frac{\theta}{3}\rho^2 + \mathcal{O}(\rho^3,\partial^2).
\label{eq:xiq}
\end{equation}

At each end, $\partial\Sigma_{(0)}$ factorizes into the two transverse directions, of total area $L^2$, and the radial endpoint.  Dividing out $L^2$, the boundary
integral reduces to the integrand at $\rho = \epsilon_{\rm uv}$. Substituting Eqs.~\eqref{eq:uv-normal} and~\eqref{eq:xiq}, a single end gives
\begin{align}
\frac{\mathcal{A}_{(1)\rm end}^{\chi}}{L^2}&=\left. \sqrt{\gamma}\, s_\rho\chi^\rho \right|_{\rho=\epsilon_{\rm uv}}=\left. \left(\frac{1}{\rho^2}\right)\left(-\frac{1}{\rho}\right)\left(\frac{\theta}{3}\rho^2\right) \right|_{\rho=\epsilon_{\rm uv}}+ \mathcal{O}(\epsilon_{\rm uv}^{0})\nonumber\\
&=-\frac{\theta}{3\epsilon_{\rm uv}} + \mathcal{O}(\epsilon_{\rm uv}^{0}),\label{eq:gauge-div-one-branch}
\end{align}
so the coefficient $-1/3$ refers to one end. Summing the two ends, the total gauge contribution is
\begin{equation}
\frac{{\mathcal{A}}_{(1)}^{\chi}}{L^2}=-\frac{\theta_{\rm L}+\theta_{\rm R}}{3\epsilon_{\rm uv}}+ \mathcal{O}(\epsilon_{\rm uv}^{0}),
\label{eq:gauge-div-two-branches}
\end{equation}
with $\theta_L$ and $\theta_R$ the values of $\theta = \partial_\mu u^\mu$ at the two boundary components, $x = x_{\rm L}$ and $x = x_{\rm R}$.

The same result follows from the transformation of the radial cutoff. The leading ultraviolet area divergence is
\begin{equation}
\frac{\mathcal{A}_{\rm (0) end}}{L^2} = \frac{1}{2z_{\rm uv}^{2}}+ \mathcal{O}(z_{\rm uv}^{0}),\qquad \frac{\mathcal{A}_{(0)}}{L^2} = \frac{1}{z_{\rm uv}^{2}}+ \mathcal{O}(z_{\rm uv}^{0}),
\label{eq:area-law}
\end{equation}
so that for a fixed FG cutoff $\rho= \epsilon_{\rm uv}$, Eq.~\eqref{eq:ef-fg-radial} gives $z_{\rm uv} = \epsilon_{\rm uv} - (\theta/3)\epsilon_{\rm uv}^{2}$. Denoting by $\mathcal{A}^{-\chi}_{(1)}$ the change of the leading area-law term induced by this shift, one end contributes
\begin{align}
\frac{\mathcal{A}^{-\chi}_{(1)\rm end}}{L^2}&=\frac{1}{2z_{\rm uv}^{2}} - \frac{1}{2\epsilon_{\rm uv}^{2}}=\frac{1}{2\epsilon_{\rm uv}^{2}}
\left[\left(1-\frac{\theta}{3}\epsilon_{\rm uv}\right)^{-2}-1\right]\nonumber\\
&=\frac{\theta}{3\epsilon_{\rm uv}} + \mathcal{O}(\epsilon_{\rm uv}^{0}),
\label{eq:cutoff-div-one-branch}
\end{align}
which is exactly opposite to Eq.~\eqref{eq:gauge-div-one-branch}. Summing the results of the two ends,
\begin{equation}
\frac{\mathcal{A}^{-\chi}_{(1)}}{L^2} = \frac{\theta_{\rm L}+\theta_{\rm R}}{3\epsilon_{\rm uv}} + \mathcal{O}(\epsilon_{\rm uv}^{0}), \qquad \frac{\mathcal{A}^{\chi}_{(1)}}{L^2} =-\frac{\theta_{\rm L}+\theta_{\rm R}}{3\epsilon_{\rm uv}} + \mathcal{O}(\epsilon_{\rm uv}^{0}),
\label{eq:cutoff-div-two-branches}
\end{equation}
and hence
\begin{equation}
\mathcal{A}^{-\chi}_{(1)} + \mathcal{A}^{\chi}_{(1)} = \mathcal{O}(\epsilon_{\rm uv}^{0}).
\label{eq:full-cancellation}
\end{equation}
Thus, the origin of the apparent divergence is purely geometrical. A surface defined by a fixed radial coordinate in EF coordinates is not the same physical cutoff surface as one defined by the same value in FG coordinates. When the metric is transformed while the regulator is kept fixed in coordinate space, the pure-gauge part of the metric gives rise to the boundary term in Eq.~\eqref{eq:gauge-div-two-branches}. Transforming the cutoff along with the coordinates then yields an equal and opposite contribution in Eq.~\eqref{eq:cutoff-div-two-branches}. Once the regulator and the extremal surface are transformed consistently, the first order entanglement entropy is gauge independent.

One may therefore perform the calculation in FG coordinates with a fixed cutoff $\rho = \epsilon_{\rm uv}$, or equivalently in EF coordinates with the shifted cutoff $z_{\rm uv} = \epsilon_{\rm uv} - (\theta/3)\epsilon_{\rm uv}^{2}$. The two prescriptions describe the same physical regulator and yield the same renormalized entanglement entropy. In the remainder of this paper we work exclusively in FG coordinates.

\section{Holographic entanglement in sound mode}
\label{sec:soundmode}
In the following sections we compute the HEE for a strip subregion. A general strip on the boundary is specified by
\begin{equation}
T=t_b,\qquad |X-x_c|\leq\frac{\ell}{2},
\end{equation}
where $t_b$ is the time on the boundary, $x_c$ the center of the strip, and $\ell$ its width. Because the strip runs along an inhomogeneous flow background, its two halves are not related by symmetry, and we treat them as two separate branches.

We examine several limiting cases and cross-check the results against the small-$\ell$ limit. Rather than working in the near boundary region, we give an integral expression for a strip of finite width in the bulk metric obtained after the first order EF-to-FG transformation, and analyze the behavior of the entanglement entropy. In addition to evaluating the first order perturbation on the original extremal surface, we solve the HRT equations of motion numerically without making a near boundary expansion and compare the numerical and perturbative results.

\subsection{Entanglement entropy of a finite strip}

We work with the asymptotically AdS$_5$ spacetime with first order hydrodynamic perturbation in EF coordinates~\cite{bhattacharyyaNonlinearFluidDynamics2008a}
\begin{align}
ds^2={}&\frac{2}{z^2}u_\mu dx^\mu dz-\frac{f(z)}{z^2}u_\mu u_\nu dx^\mu dx^\nu+\frac{1}{z^2}P_{\mu\nu}dx^\mu dx^\nu\cr
&+\frac{2\zeta}{z^2}F(z)\sigma_{\mu\nu}dx^\mu dx^\nu+\frac{2}{3z}u_\mu u_\nu \theta  dx^\mu dx^\nu-\frac1z u^\rho\partial_\rho(u_\mu u_\nu)dx^\mu dx^\nu+O(\partial^2),
\label{sound-EF-metric}
\end{align}
where
\begin{align}
&f(z)=1-\frac{z^4}{\zeta^4}, \qquad P_{\mu\nu}=\eta_{\mu\nu}+u_\mu u_\nu, \qquad  T_{\rm H}=\frac1{\pi\zeta},\nonumber\\
&F(z)=\frac14\left(\log\frac{(z+\zeta)^2(z^2+\zeta^2)}{\zeta^4}-2\tan^{-1}\frac{\zeta}{z}+\pi\right).
\label{sound-functions}
\end{align}
The boundary coordinates are $x^\mu=(t,x,y_1,y_2)$, and the sound wave propagates along $x$ with four-velocity $u^\mu=\gamma(1,v,0,0)$ and  temperature $T_{\rm H}(x)=1/(\pi\zeta(x))$. 
The sound mode is described by the dispersion relation
 \begin{align}
\Phi_\lambda(t,x)&=\exp[-i(\omega_\lambda t-kx)],&\omega_\lambda&=-\lambda\frac{k}{\sqrt3}-i\frac{\zeta_0k^2}{6}+O(k^3),&\lambda&=\pm1,
\label{sound-phase}
\end{align}
with the hydrodynamic fields linearized as
\begin{align}
\zeta&=\zeta_0\left(1+\varepsilon\Phi_\lambda\right),&v&=\left(\lambda\sqrt3+ i\frac{k\zeta_0}{2}\right)\,\varepsilon\Phi_\lambda,
\label{sound-fields}
\end{align}
where $\zeta_0$ is the background value of the temperature parameter. 

Near the AdS boundary $z\to 0$, Eq.~\eqref{sound-EF-metric} expands as
\begin{align}
    ds^2 & = \frac{1}{z^2}\left( 2u_\mu dx^\mu dz +\eta_{\mu\nu} dx^\mu dx^\nu \right) + \frac{1}{z}\left( 2\sigma_{\mu\nu} + \frac{2}{3}u_\mu u_\nu \theta - u^\rho \partial_\rho (u_\mu u _\nu) \right) dx^\mu dx^\nu \cr
    &\qquad+ z^2\left(\frac{1}{\zeta^4}u_\mu u_\nu - \frac{1}{2\zeta^3}\sigma_{\mu\nu}\right)dx^\mu dx^\nu + \mathcal{O}(z^3,\partial^2),
\end{align}
where we used $f(z)\sim1$, $F(z)\sim z/\zeta-z^4/(4\zeta^4)$. 

The near boundary transformation
\begin{align}
    z &= \rho -\frac{\theta}{3} \rho^2 +O(\rho^3), \cr
    t &= T - \rho +O(\rho^3), \cr
    x & = X - \rho v+ \rho^2 \partial_t v +O(\rho^3)
\label{eq:nb-transform}
\end{align}
removes them and brings the metric to FG form,
\begin{align}
    ds^2 & = \frac{d\rho^2}{\rho^2} + \frac{1}{\rho^2} \left(\eta_{\mu\nu} + \rho^4 g^{\langle 4\rangle}_{\mu\nu} + \cdots \right)dX^\mu dX^\nu, \cr
    g^{\langle 4\rangle}_{\mu\nu}  & = \frac{1}{4\zeta^4}\eta_{\mu\nu}+\frac{1}{\zeta^4}u_\mu u_\nu - \frac{1}{2\zeta^3} \sigma_{\mu\nu}.
\end{align}
$g^{\langle 4\rangle}_{\mu\nu}$ is the $\rho^4$ part of the FG expansion. For a strip of finite width we need the complete EF-to-FG transformation, which to first order in derivatives reads
\begin{align}
z &= s(\rho) \left(1 - \frac{\mathcal{K}(s)}{3}\theta\right) + \mathcal{O}(\partial^2), \cr
t &= T - \mathcal{K}(s)u^t + \mathcal{X}_a(s)a^t + \frac{\mathcal{X}_\theta(s)}{3}\theta u^t + \mathcal{O}(\partial^2), \cr
x &= X - \mathcal{K}(s)u^x + \mathcal{X}_a(s)a^x + \frac{\mathcal{X}_\theta(s)}{3}\theta u^x + \mathcal{O}(\partial^2),
\label{eq:fg-transform}
\end{align}
with $s(\rho)$ the radial map of the background. The derivation of this transformation is given in Appendix \ref{sec:A}. Since $\mathcal{K}(s)\simeq \rho$, $\mathcal{X}_a(s)\simeq \rho^2$, $\theta\simeq\partial_x v$ and $a^x\simeq\partial_t v$ near the boundary, Eq.~\eqref{eq:nb-transform} is recovered as a special case. The general FG metric has $g_{\rho\rho}=1/\rho^2$ and $g_{\rho\mu}=0$. For the present solution it takes the form \cite{caldarelliAdSRicciflatCorrespondence2014}
\begin{align}
ds^2_{\text{FG}} &= \frac{d\rho^2}{\rho^2}  + \frac{1}{\rho^2}\bigg(
(1+\chi)P_{\mu\nu} - \frac{(1-\chi)^2}{1+\chi}u_\mu u_\nu \nonumber\\
&\quad + \zeta(1+\chi)\log\left(\frac{1-\chi}{1+\chi}\right)\,\sigma_{\mu\nu}
\bigg) dX^\mu dX^\nu + O(\partial^2),
\label{eq:fg-metric}
\end{align}
with $\chi=\rho^4/(4\zeta^4)$. The acceleration and expansion terms are cancelled exactly by the coordinate corrections, so only the shear tensor survives at first order.

For the extremal surface, we work directly in FG coordinates and set $T=t_b$ and $X=X(\rho)$. The static background has spatial metric
\begin{equation}
 ds^2\big|_{T=t_b}=\frac{1}{\rho^2}\Big(d\rho^2+a(\rho)\left(dX^2+dY_1^2+dY_2^2\right)\Big),\qquad a(\rho)=1+\frac{\rho^4}{4\zeta_0^4}.
\end{equation}
The area functional, including both branches of the surface, is
\begin{equation}
 \mathcal{A}(\Sigma_{(0)})=2L^2\int_{\epsilon_{\rm uv}}^{\rho_*}\frac{d\rho}{\rho^3}\,a(\rho)\sqrt{1+a(\rho)X'(\rho)^2},
\end{equation}
where $\rho_*$ is the turning point and $L^2$ is the transverse area.  Translation invariance in $X$ gives the conserved quantity
\begin{equation}
 \left|\frac{a(\rho)^2X'(\rho)}{\rho^3\sqrt{1+a(\rho)X'(\rho)^2}}\right|=\frac{a(\rho_*)^{3/2}}{\rho_*^3}.
\end{equation}
Denoting
\begin{equation}
 \alpha=\frac{\rho}{\rho_*},\qquad\beta=\frac{\rho_*}{\sqrt{2}\,\zeta_0},\qquad a(\alpha)=1+\beta^4\alpha^4,\qquad a_*=1+\beta^4.
\end{equation}
Then the profile of either branch satisfies
\begin{equation}
 |X'(\rho)|=\frac{\alpha^3a_*^{3/2}}{\sqrt{a(\alpha)}\sqrt{a(\alpha)^3-\alpha^6a_*^3}},
 \label{eq:extremal-Xp}
\end{equation}
and the turning point relation of the bulk extremal surface follows directly from this FG profile:
\begin{align}
\frac{\ell}{2}&=\int_0^{\rho_*}d\rho\,|X'(\rho)|=\rho_* I_\ell(\beta),\quad I_\ell(\beta)=\int_0^1 d\alpha\,\frac{\alpha^3a_*^{3/2}}{\sqrt{a(\alpha)}\sqrt{a(\alpha)^3-\alpha^6a_*^3}},
\label{eq:FG-width}
\end{align}
For $0\leq\beta<1$, the same integral has the convergent series representation
\begin{equation}
 I_\ell(\beta)=\frac{1}{6\sqrt{1+\beta^4}}\sum_{n=0}^{\infty}\frac{(1/2)_n}{n!}\left(\frac{4\beta^4}{(1+\beta^4)^2}\right)^n B\left(\frac{2n+2}{3},\frac12\right).
 \label{eq:FG-width-series}
\end{equation}

Consequently, the zero-order entropy can be written as
\begin{equation}
 \frac{S_{(0)}}{L^2}=\frac{1}{4G_5\epsilon_{\rm uv}^2}+\frac{I_A(\beta)}{2G_5\rho_*^2}+O(\epsilon_{\rm uv}^2),
 \label{eq:FG-zero-order-entropy}
\end{equation}
where its finite part is defined by
\begin{equation}
 I_A(\beta)=\int_0^1\frac{d\alpha}{\alpha^3}\left(\frac{a(\alpha)^{5/2}}{\sqrt{a(\alpha)^3-\alpha^6a_*^3}}-1
 \right)-\frac12.
 \label{eq:FG-finite-area}
\end{equation}

For a small strip, $\beta\ll1$, and
\begin{equation}
 I_\ell(0)=\int_0^1\frac{\alpha^3\,d\alpha}{\sqrt{1-\alpha^6}}=\frac16 B\left(\frac23,\frac12\right),
\end{equation}
Eq.~\eqref{eq:FG-width} therefore yields
\begin{equation}
 \rho_*=\frac{3\ell}{B(2/3,1/2)}+O\!\left(\frac{\ell^5}{\zeta_0^4}\right).
 \label{eq:qstar-small}
\end{equation}
As a check, $I_A(0)=-B(2/3,1/2)/12$, reproducing the pure AdS finite term of the strip entropy.

We now turn to the first order perturbation. The background induced metric and its determinant are
\begin{align}
 h_{(0)\rho\rho} = \frac{a(\alpha)^3}{\rho^2 \left(a(\alpha)^3-\alpha^6 a_*^3\right)}, \qquad
 h_{(0)Y_i Y_i} = \frac{a(\alpha)}{\rho^2}, \qquad
 \sqrt{h_{(0)}} = \frac{a(\alpha)^{5/2}}{\rho^3\sqrt{\left(a(\alpha)^3-\alpha^6 a_*^3\right)}}.
\end{align}
The shear enters the FG metric through the kernel
\begin{align}
    \mathcal K_{\rm FG}(\rho)
    =\frac{\zeta_0(1+\chi)}{\rho^2}\log\left(\frac{1-\chi}{1+\chi}\right),
\end{align}
The spatial bulk metric perturbations relevant for the area pullback are
\begin{align}
     h_{(1)\rho\rho}&=\left(-\frac{\rho^2}{\zeta_0^4}
       +\frac{2}{\sqrt{3}}i\lambda k \mathcal K_{\rm FG}(\rho)\right)\Phi_\lambda X'(\rho)^2,\cr
     h_{(1)y_iy_i}&=\left(-\frac{\rho^2}{\zeta_0^4}
       -\frac{1}{\sqrt{3}}i \lambda k \mathcal K_{\rm FG}(\rho)\right)  \Phi_\lambda,
\end{align}
The strip is $T=t_b$ with $X_\pm(\rho)=x_c\pm\Delta X(\rho)$,
\begin{align}
  X_\pm(\rho) = x_c \pm \rho_* \int_\alpha^1 dv\,\frac{v^3 a_*^{3/2}}{\sqrt{a(v)}\sqrt{\left(a(v)^3-v^6 a_*^3\right)}}.
\label{eq:Xpm}
\end{align}
For a single sound mode $\Phi_\lambda$, the first order variation of the entanglement entropy is then
\begin{align}
 S_{(1)} &= \frac{ L^2}{8 G_5} \int_0^{\rho_*} \frac{d\rho}{\rho\sqrt{a(\alpha)^3-\alpha^6a_*^3}}\,\Bigg[
-\frac{\rho^2}{\zeta_0^4}\left(
\frac{\alpha^6 a_*^3}{a(\alpha)^{3/2}}+ 2 a(\alpha)^{3/2}\right)
+\frac{2i\lambda k}{\sqrt{3}}\mathcal{K}_{\rm FG}(\rho)\left(\frac{\alpha^6 a_*^3}{a(\alpha)^{3/2}} - a(\alpha)^{3/2}\right)
\Bigg] \nonumber\\
&\quad\times\big[\Phi_\lambda(t_b,X_+(\rho))+\Phi_\lambda(t_b,X_-(\rho))\big].
\label{eq:deltaS-general}
\end{align}
Both branches must be retained. With $X_\pm$ as in Eq.~\eqref{eq:Xpm},
\begin{align}
  \Phi_\lambda(t_b,X_+)+\Phi_\lambda(t_b,X_-) = 2\Phi_\lambda(t_b,x_c)\cos\left[ k \rho_* \int_\alpha^1 dv\,\frac{v^3 a_*^{3/2}}{\sqrt{a(v)}\sqrt{a(v)^3-v^6a_*^3}} \right].
\end{align}

\begin{figure}[htbp]
  \includegraphics[width=0.8\linewidth]{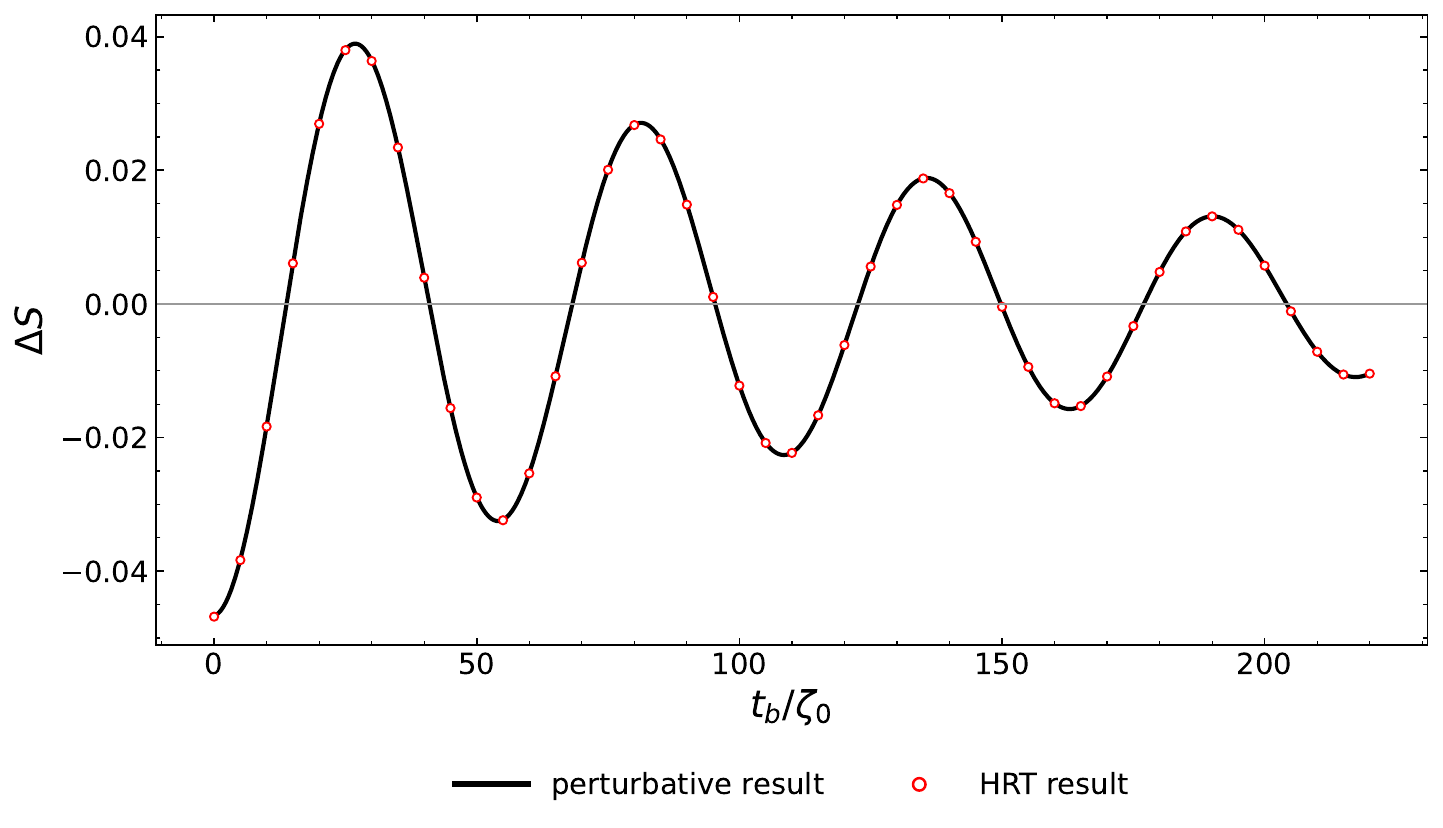}
  \caption{\justifying Time dependence of the variation of the dimensionless entanglement entropy $\Delta S =  \frac{4G_5\zeta_0^2}{L^2}S_{(1)}$ for a single strip with $x_c=0$ in the presence of a sound mode. The entanglement entropy variation oscillates in time and gradually decays to zero as the background returns to equilibrium.}
  \label{fig:strip_time}
\end{figure}

\begin{figure}[htbp]
  \includegraphics[width=0.8\linewidth]{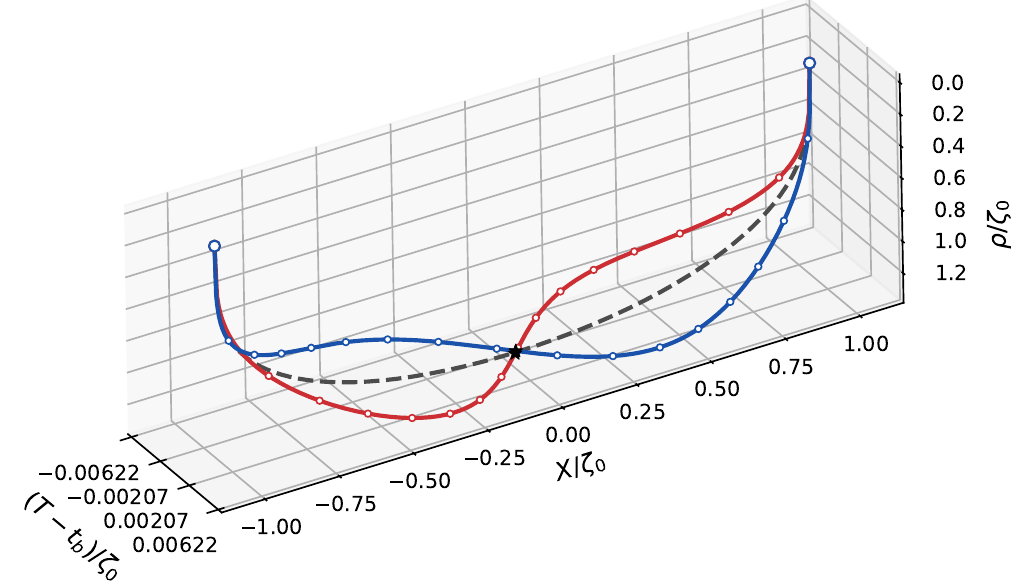}
  \caption{\justifying Embedding of the HRT extremal surfaces in $(\rho,X,T)$ coordinates. The gray dashed curve shows the static reference surface, while the blue and red curves correspond to the same sound mode with amplitudes $+\varepsilon$ and $-\varepsilon$. Unlike the static surface, the dynamical HRT surfaces are not restricted to a constant-$T$ slice. }
  \label{fig:extremal_txq}
\end{figure}

When $k\ell\ll1$, the cosine may be replaced by unity,
\begin{align}
   \Phi_\lambda(t_b,X_+)+\Phi_\lambda(t_b,X_-) = 2\Phi_\lambda(t_b,x_c),
\end{align}
the two phases combine into a common center phase multiplied by an even cosine factor. Since the cosine is an even function, the phase factor does not generate any term linear in $k$. Consequently, the contribution to the area at first order in the derivative expansion arises entirely from the normalizable shear term in the metric perturbation above. In our numerical calculations, we take $\zeta_0=1.0$, $\ell =2.0$, $k=0.2$, and $\varepsilon=0.01$. We evaluate the perturbation of entanglement entropy by using two approaches: the perturbative calculation described above and a direct numerical solution of the HRT equations in the first order FG metric with its full radial dependence. The comparison is shown in Figure \ref{fig:strip_time}. The HRT equations for the corresponding geodesics are solved numerically using a boundary-value solver, and the resulting extremal surface embedding in $(\rho,X,T)$ coordinates is shown in Figure \ref{fig:extremal_txq}.

The small strip limit provides a useful check. For $\beta\ll1$,
\begin{align}
   a(\alpha)\simeq 1,\quad \mathcal{K}_{\rm FG}(\rho)\simeq -\frac{\rho^2}{2\zeta_0^3},
\end{align}
Eq.~\eqref{eq:deltaS-general} becomes
\begin{align}
S_{(1)} &\simeq \frac{ L^2}{4 G_5} \Phi_\lambda(t_b,x_c)
\left(
-\frac{1}{\zeta_0^4}\int_0^{\rho_*} d\rho \frac{\rho\left(2+(\rho/\rho_*)^6\right)}{\sqrt{1-(\rho/\rho_*)^6}}
+\frac{i\lambda k}{\sqrt{3}\zeta_0^3}\int_0^{\rho_*} d\rho\, \rho\sqrt{1-(\rho/\rho_*)^6}
\right)\cr
&\simeq
-\frac{9 L^2 \ell^2}{10 G_5 \zeta_0^4}
\frac{B(1/3,1/2)}{B(2/3,1/2)^2}
\Phi_\lambda(t_b,x_c)
\left(
1-\frac{i\lambda k \zeta_0}{4\sqrt{3}}
\right),
\label{eq:deltaS-small}
\end{align}
the dissipative term is finite and produces a phase shift, whereas the whole response vanishes as $\ell^2$ when $\ell\to0$.

In the opposite limit $\rho_*\to\sqrt2\,\zeta_0$, or $\beta\to1$, the width diverges logarithmically,
\begin{align}
  \ell \simeq \frac{\sqrt{6}\,\zeta_0}{3}\log \frac{1}{1-\beta^4}+O(1).
\end{align}
The leading ideal, near-horizon contribution approaches
\begin{align}
S_{(1)}\simeq-\frac{3 L^2}{4 G_5 \zeta_0^3}\Phi_\lambda(t_b,x_c)\int_{-\ell/2}^{\ell/2} dx\, e^{ikx}=-\frac{3 L^2 \ell}{4 G_5 \zeta_0^3}\Phi_\lambda(t_b,x_c)\, \frac{\sin \frac{k\ell}{2}}{\frac{k\ell}{2}},
\end{align}
which therefore approaches the integral of the perturbed thermal entropy density over the strip. Relative to the homogeneous volume-law scaling, spatial averaging introduces the factor $\sin(k\ell/2)/(k\ell/2)$. For $k\ell\ll1$ this is just the volume law. 

Furthermore, the $O(k)$ shear contribution in Eq.~\eqref{eq:deltaS-small} also carries the overall factor $L^2$, reflecting extensivity in the transverse directions. This transverse area scaling should not be confused with the UV area law divergence of the entanglement entropy. The sound modes make this subleading term decay with time, as expected near equilibrium. That no new UV divergence appears is consistent with the fixed source FG expansion: the sound wave modifies the normalizable stress tensor while leaving the boundary sources and the geometry of the entangling surface fixed. Therefore, its $O(k)$ contribution is naturally interpreted as the entanglement response to the viscous part $-2\eta\sigma_{\mu\nu}$ of the hydrodynamic stress tensor.

\subsection{Oscillations of mutual information}

For two parallel strips of widths $\ell_A$ and $\ell_B$ separated by a distance $h$, there are two possible configurations for the extremal surface.
\begin{equation}
S(A\cup B) = \min\big[S(\ell_A) + S(\ell_B),\, S(h) + S(\ell_A + \ell_B + h)\big].
\end{equation}

\begin{figure}[ht]
  \includegraphics[width=0.9\linewidth]{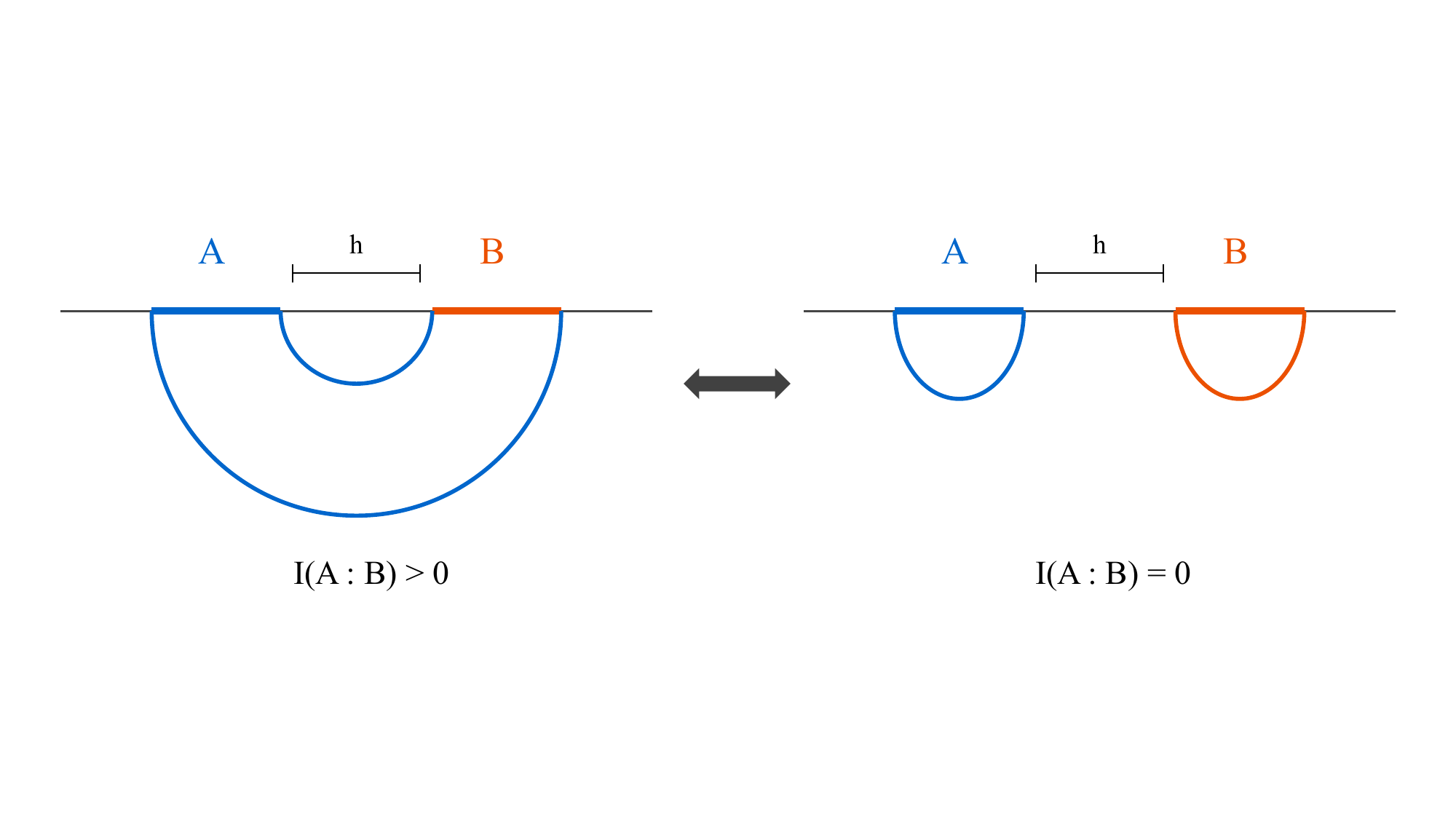}
  \caption{\justifying The connected and disconnected configurations of the extremal surface for two strips. When the connected configuration dominates, the mutual information is positive. When the disconnected configuration dominates, it vanishes. As the critical gap oscillates, the dominant HRT configuration can alternate between the two.}
  \label{fig:mit}
\end{figure}

\begin{figure}[ht]
\centering
\captionsetup[subfigure]{
  justification=centering,
  singlelinecheck=false
}
  \begin{subfigure}[b]{0.48\linewidth}
    \centering
    \includegraphics[width=\linewidth]{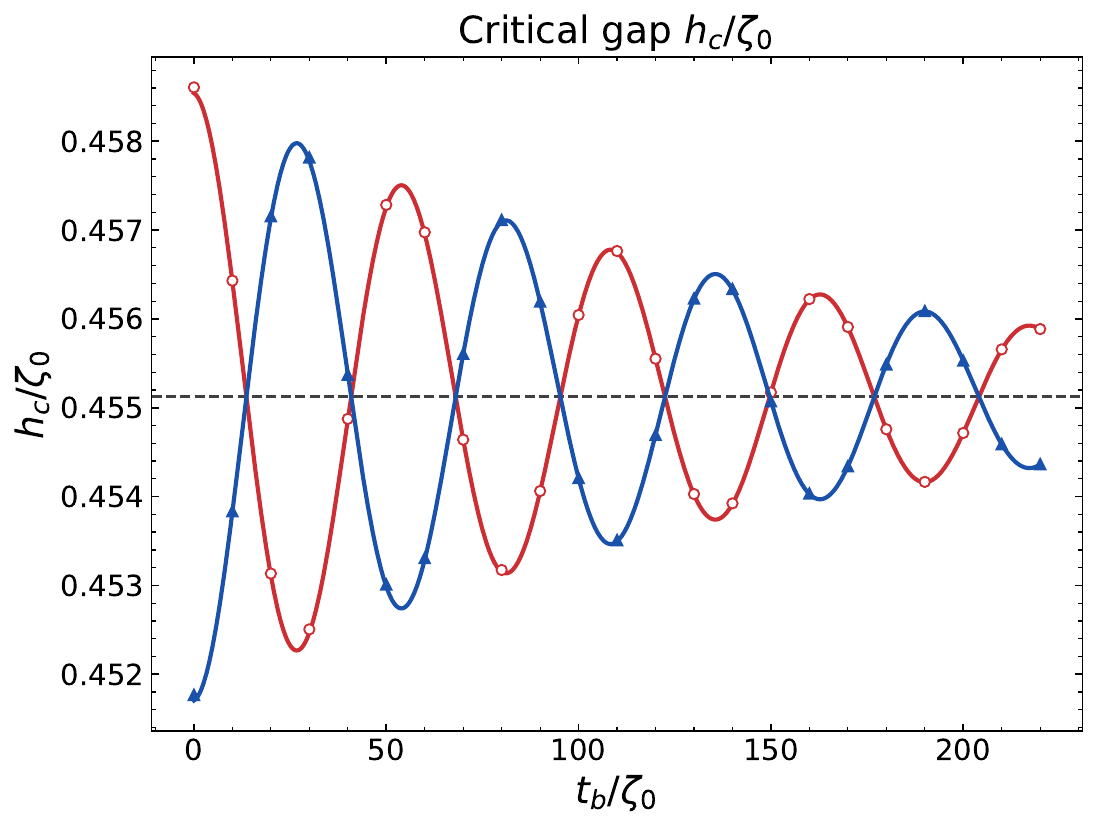}
    \caption{}
    \label{fig:hc_gap}
  \end{subfigure}%
  \hfill
  \begin{subfigure}[b]{0.48\linewidth}
    \centering
    \includegraphics[width=\linewidth]{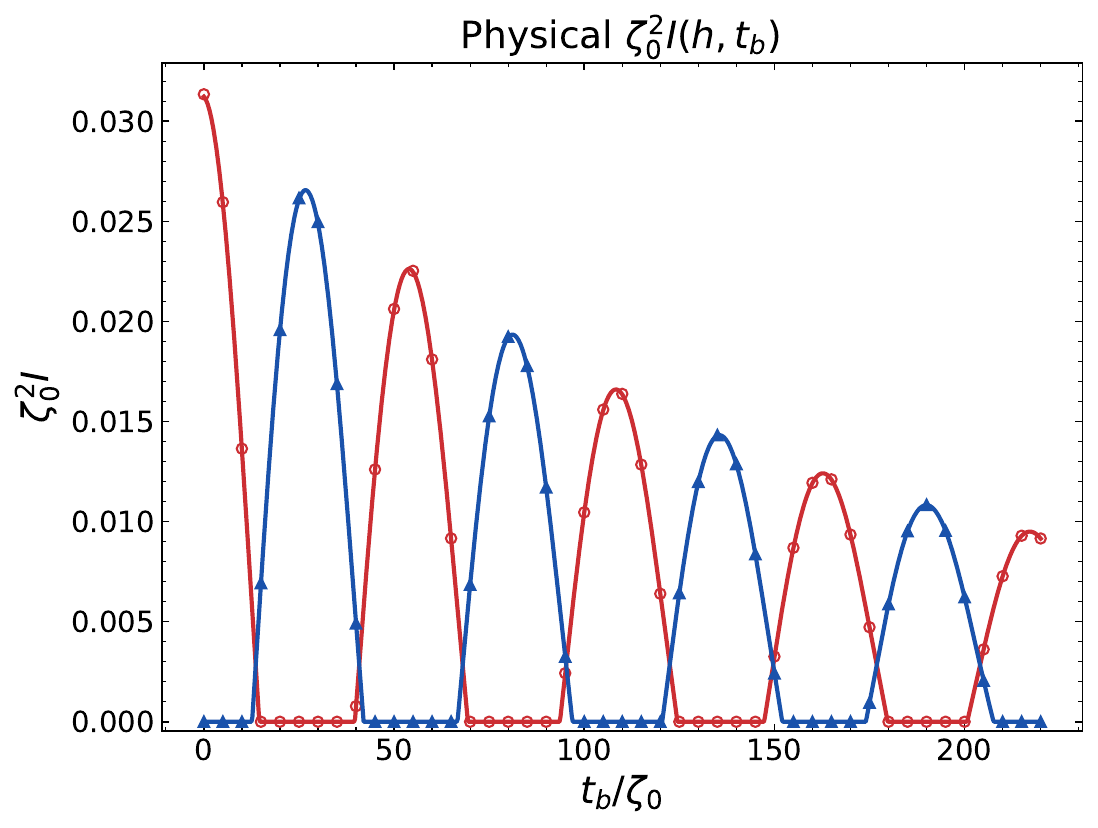}
    \caption{}
    \label{fig:physical_mi}
  \end{subfigure}
  \caption{\justifying For both panels, we set $\ell/\zeta_0=1$,
  $k\zeta_0=0.2$, $\varepsilon=0.01$, and $x_0=0$.
  (a) The critical separation $h_c/\zeta_0$ as a function of time.
  The critical separation oscillates around its static value
  $h_c^{[0]}/\zeta_0\simeq 0.4551$ due to the sound mode.
  (b) The mutual information $\zeta_0^2 I(h,t_b)$.
  At a given time, the mutual information vanishes for $h>h_c(t_b)$,
  while for separations within the oscillatory transition region
  it can switch between a finite value and zero, corresponding
  to the connected and disconnected HRT configurations.}
  \label{fig:gap_mi}
\end{figure}

The mutual information is then
\begin{equation}
I(A:B) = \max\big\{0,\, S(\ell_A) + S(\ell_B) - S(h) - S(\ell_A + \ell_B + h)\big\}.
\end{equation}
For strips of equal width, $\ell_A = \ell_B = \ell$, this reduces to
\begin{equation}
I(A:B) = \max\big\{0,\, 2S(\ell) - S(h) - S(2\ell + h)\big\},
\end{equation}
and the transition point $h_c$ is determined by
\begin{equation}
2S(\ell) = S(h_c) + S(2\ell + h_c).
\end{equation}
The UV-divergent terms cancel, leaving a finite mutual information that is strongly affected by the sound mode. Let $h_c^{[0]}$ denote the transition point of the static background without the sound mode,
\begin{equation}
2S_{(0)}(\ell) - S_{(0)}(h_c^{[0]}) - S_{(0)}(2\ell +h_c^{[0]}) = 0.
\label{eq:static-transition}
\end{equation}
In the presence of the sound mode the mutual information necessarily depends on the central position of the strips through the phase factor, which breaks translation invariance. Writing $S(\ell,x)$ for the entanglement entropy of a strip of width $\ell$ centered at $x$, and taking the two strips to be centered at $x_A$ and $x_B$ with $x_0$ the center of the pair, we define
\begin{equation}
F = S(\ell,x_A) + S(\ell,x_B) - S(h,x_0) - S(2\ell+h,x_0),
\end{equation}
with
\begin{equation}
x_A = x_0 - \frac{\ell+h}{2},\qquad x_B = x_0 + \frac{\ell+h}{2}.
\end{equation}
The transition point then shifts to $h_c = h_c^{[0]} + \delta h_c$, and Eq.~\eqref{eq:static-transition} gives
\begin{equation}
\delta h_c = \frac{\delta F(h_c^{[0]},x_0,t_b)}{S_{(0)}'(h_c^{[0]}) + S_{(0)}'(2\ell + h_c^{[0]})},
\end{equation}
the shift oscillates with the sound mode and inherits its damping, leading to a time-dependent oscillation of the mutual information. Denoting the maximal amplitude of $\delta h_c$ by $H$, the critical separation varies within the interval $(h_c^{[0]} - H,\,h_c^{[0]} + H)$. The numerical results of the critical gap $h_c/\zeta_0$ and the normalized mutual information $\zeta_0^2 I(h,t_b)$ are shown in Figure \ref{fig:gap_mi}, where the perturbative calculation is compared with the numerical results from solving equations of the HRT surface. Whenever the separation $h$ lies in this range, the dominant extremal surface alternates between the connected and disconnected configurations, and the mutual information correspondingly switches between a finite value and zero. Consequently, the transition is an oscillatory change in the topology of the extremal surface, or equivalently in the entanglement wedge connectivity, as shown in Figure \ref{fig:mit}.

\section{Holographic entanglement in the dual of a dumb hole}
\label{sec:dumbhole}

In this section, we first consider the relativistic fluid studied in Ref.~\cite{geHolographicInterpretationAcoustic2015a} and take the cutoff surface to the asymptotic AdS boundary. A stationary one-dimensional flow on a flat boundary cannot form a smooth, localized acoustic horizon while obeying the ideal hydrodynamic equations.  We remove this obstruction by replacing the flat transverse geometry with a slowly varying warped section of radius $R(x)$. The fluid equations then admit two first integrals and reduce to a relativistic nozzle equation, the one-dimensional steady flow relation in which the warp factor $R(x)$ plays the role of the nozzle cross section. We derive the regularity and flux conditions at the sonic point, give an analytic global profile and construct the corresponding acoustic metric.

\subsection{Setup}

We take the neutral conformal fluid of Ref.~\cite{geHolographicInterpretationAcoustic2015a}, with ideal stress tensor $T^{[0]\mu\nu}=(\epsilon+p)u^\mu u^\nu+p\,g_{\rm B}^{\mu\nu}$, $u^\mu u_\mu=-1$, and equation of state
\begin{equation}
 \epsilon=3p,\qquad p=p_0T_{\rm H}^4,\qquad s=\frac{d p}{d T_{\rm H}}=4p_0T_{\rm H}^3,\qquad c_{\rm s}^2=\frac{d p}{d\epsilon}=\frac{1}{3},
 \label{eq:eos}
\end{equation}
Due to the factor $R(x)$, the original boundary Minkowski metric is replaced by $g_{\rm B}^{\mu\nu}$ here. Recall that $T_{\rm H}=1/(\pi\zeta)$. The conservation equation $\nabla_\mu T^{[0]\mu\nu}=0$ splits into the entropy-conservation law and the Euler equation,
\begin{align}
 \nabla_\mu(su^\mu)&=0,\\
 a_\lambda-P_\lambda{}^\mu\nabla_\mu\log\zeta &=0,
 \label{eq:euler}
\end{align}
in which $a_\lambda\equiv u^\mu\nabla_\mu u_\lambda$ and $P_\lambda{}^\mu=\delta_\lambda{}^\mu+u_\lambda u^\mu$. These are the equations that the background flow must satisfy before its phonon perturbations can consistently be interpreted in an acoustic metric.

We consider a stationary flow in the $x$ direction,
\begin{equation}
 u^\mu=\gamma(1,v(x),0,\cdots,0),
 \label{eq:velocity}
\end{equation}
On the flat boundary
\begin{equation}
 d s_{\rm B}^2=-d t^2+d x^2+\delta_{ab}d y^a d y^b,
 \label{eq:flat-boundary}
\end{equation}
the $x$ component of Eq.~\eqref{eq:euler} reduces to $\partial_x(\log\zeta)=\gamma^2vv'=\gamma'/\gamma$, giving a first integral,
\begin{equation}
 \zeta=\zeta_*\gamma,
 \label{eq:bernoulli-flat}
\end{equation}
with $\zeta_*$ the Bernoulli constant of the inverse temperature parameter. And the entropy conservation, $s=4p_0/(\pi^3\zeta^3)$, gives a second one,
\begin{equation}
 \frac{\gamma v}{\zeta^3}={\cal J} .
 \label{eq:flux-flat}
\end{equation}
Eliminating $\zeta$ between Eqs.~\eqref{eq:bernoulli-flat} and
\eqref{eq:flux-flat}, we obtain
\begin{equation}
F(v)\equiv v(1-v^2)=\zeta_*^3{\cal J} .
\label{eq:F-flat}
\end{equation}
Since the right-hand side is constant, differentiating Eq.~\eqref{eq:F-flat} gives $(1-3v^2)v'=-3(v^2-c_{\rm s}^2)v'=0$, where $c_{\rm s}^2=1/3$. More directly, Eq.~\eqref{eq:F-flat} itself rules out a smooth transonic flow on a flat boundary. On the physical interval $0<v<1$, the function $F(v)$ has a unique maximum at $v=c_{\rm s}$. 
For $0<\zeta_*^3{\cal J} <F(c_{\rm s})$, Eq.~\eqref{eq:F-flat} admits two positive roots, one subsonic and one supersonic. These roots belong to two discrete branches and cannot be connected by a smooth stationary solution. A transition between them would require a discontinuity, whose treatment lies outside the smooth ideal flow ansatz considered here. If instead $\zeta_*^3{\cal J}=F(c_{\rm s})$,  the unique solution on $0<v<1$ is $v(x)\equiv c_{\rm s} $, so that $v'=0$ everywhere. The corresponding acoustic surface gravity, and hence the acoustic Hawking temperature, therefore vanishes. Thus a smooth localized transonic background cannot be realized on the
strictly flat boundary within the stationary ideal flow ansatz.

\subsection{Construction of a dumb hole}

We now replace the metric \eqref{eq:flat-boundary} by
\begin{equation}
 d s_{\rm B}^2=-d t^2+d x^2+R^2(x)d\Sigma_{2,\kappa}^2,
 \label{eq:warped-boundary}
\end{equation}
in which the transverse metric has constant curvature and is normalized such that
\begin{equation}
 \cR[\Sigma_{2,\kappa}]=2\kappa, \qquad \kappa=0,+1,-1.
\end{equation}
The $t$--$x$ part of Eq.~\eqref{eq:warped-boundary} is flat, so the $x$ component of the Euler equation is unchanged, and the Bernoulli integral is the same as that on the flat boundary, i.e., Eq.~\eqref{eq:bernoulli-flat}. The entropy current, on the other hand, now feels the transverse volume factor $R^2(x)$. Using $s\propto\zeta^{-3}$ and absorbing the constant $4p_0/\pi^3$ into the flux,   $\nabla_\mu(su^\mu)=R^{-2}\partial_x(R^2s\gamma v)=0$ gives the second integral
\begin{equation}
 \frac{R^2(x)\gamma(x)v(x)}{\zeta^3(x)}={\cal J}.
\end{equation}
Writing $\zeta=\zeta_*\gamma$, the two integrals combine into the exact
algebraic relation
\begin{equation}
 {\cal J}=\frac{R^2\gamma v}{\zeta^3}=\frac{R^2}{\zeta_*^3}v\bigl(1-v^2\bigr).
\end{equation}
Equivalently $F(v(x))\equiv v(x)(1-v^2(x))={\cal J}\zeta_*^3\,R^{-2}(x)$. Its logarithmic derivative is the nozzle equation
\begin{equation}
 \frac{1-3v^2}{v(1-v^2)}v'=-2\frac{R'}{R}.
 \label{eq:nozzle-equation}
\end{equation}
The left hand side is controlled by the single function $F(v)=v(1-v^2)$, which has a unique maximum on $0<v<1$ at
\begin{equation}
 v_{\rm h}=c_{\rm s}=\frac{1}{\sqrt{3}}.
\end{equation}
Since $F(v)\le F(c_{\rm s})$, a smooth transonic solution can reach the sonic value only where $\frac{{\cal J}\zeta_*^3}{R^2(x)}$ attains its maximum, namely at a local minimum of $R(x)$. Moreover, evaluating \eqref{eq:nozzle-equation} at the sonic point shows that a finite $v'(x_{\rm h})$ requires
\begin{equation}
 R'(x_{\rm h})=0,\qquad R(x_{\rm h})=R_{\rm h}>0
\end{equation}
and the entropy flux is not free but tuned to
\begin{equation}
 {\cal J}\zeta_*^3=R_{\rm h}^2F(c_{\rm s})=\frac{2}{3\sqrt{3}}R_{\rm h}^2 .
\end{equation}


Next, we choose the smooth double-throat geometry \cite{Das:2010mk}
\begin{equation}
R(x)=\left((x^2-a^2)^2+R_{\min}^4\right)^{1/4},\qquad a>0,\qquad R_{\min}>0 ,
\end{equation}
which has two equivalent nondegenerate minima at $x=\pm a$,
\begin{equation}
R(\pm a)=R_{\min},\qquad R'(\pm a)=0,\qquad R''(\pm a)=\frac{2a^2}{R_{\min}^3}>0,
\label{eq:R-properties}
\end{equation}
and a local maximum at $x=0$. Hence the sonic points are $x_{\rm h}^{(\pm)}=\pm a$, with $R_{\rm h}=R_{\min}$, and
\begin{equation}
v'(-a)=+\frac{2a}{3R_{\min}^2}, \qquad v'(+a)=-\frac{2a}{3R_{\min}^2}.
\label{eq:RA-horizon-slopes}
\end{equation}
For a flow toward increasing $x$, the first crossing is from subsonic to supersonic and therefore corresponds to an acoustic black hole horizon, while the second is the reverse crossing and corresponds to an acoustic white hole horizon.

\begin{figure}[htbp]
\centering
\captionsetup[subfigure]{
  justification=centering,
  singlelinecheck=false
}
\begin{subfigure}[b]{0.48\linewidth}
  \centering
  \includegraphics[width=\linewidth]{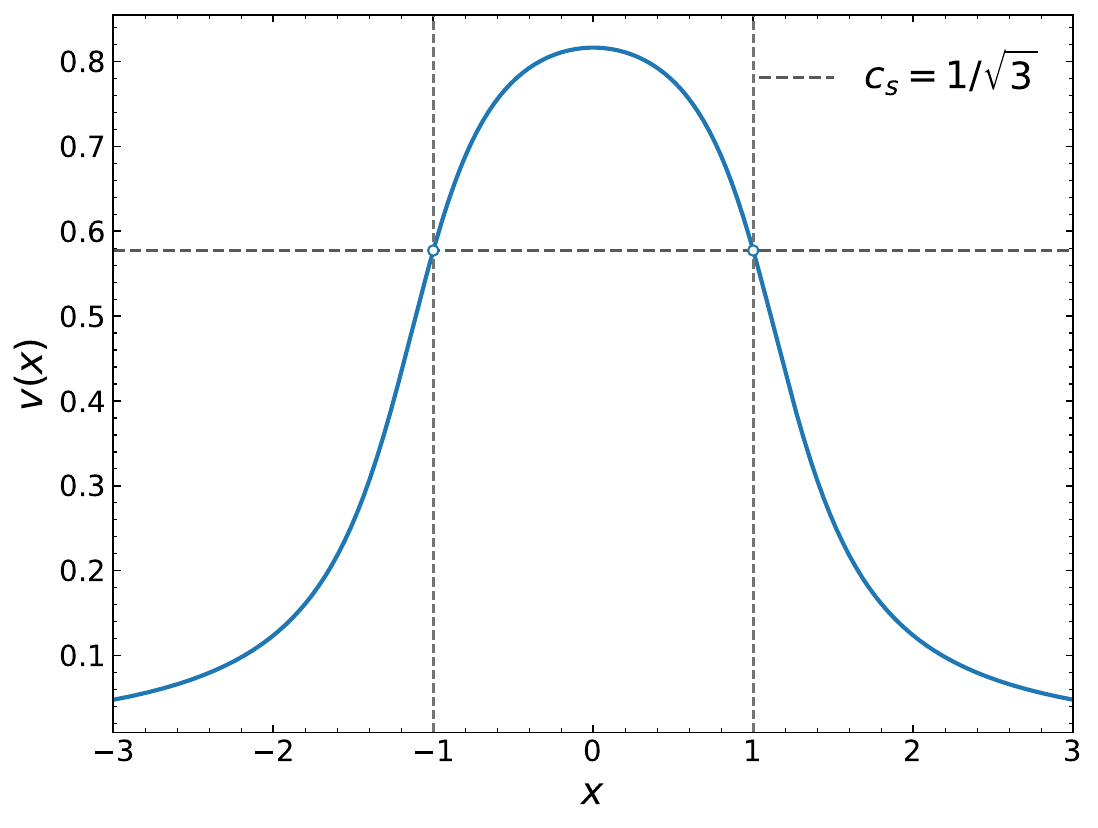}
  \caption{}
  \label{fig:v_profile}
\end{subfigure}%
\hfill
\begin{subfigure}[b]{0.48\linewidth}
  \centering
  \includegraphics[width=\linewidth]{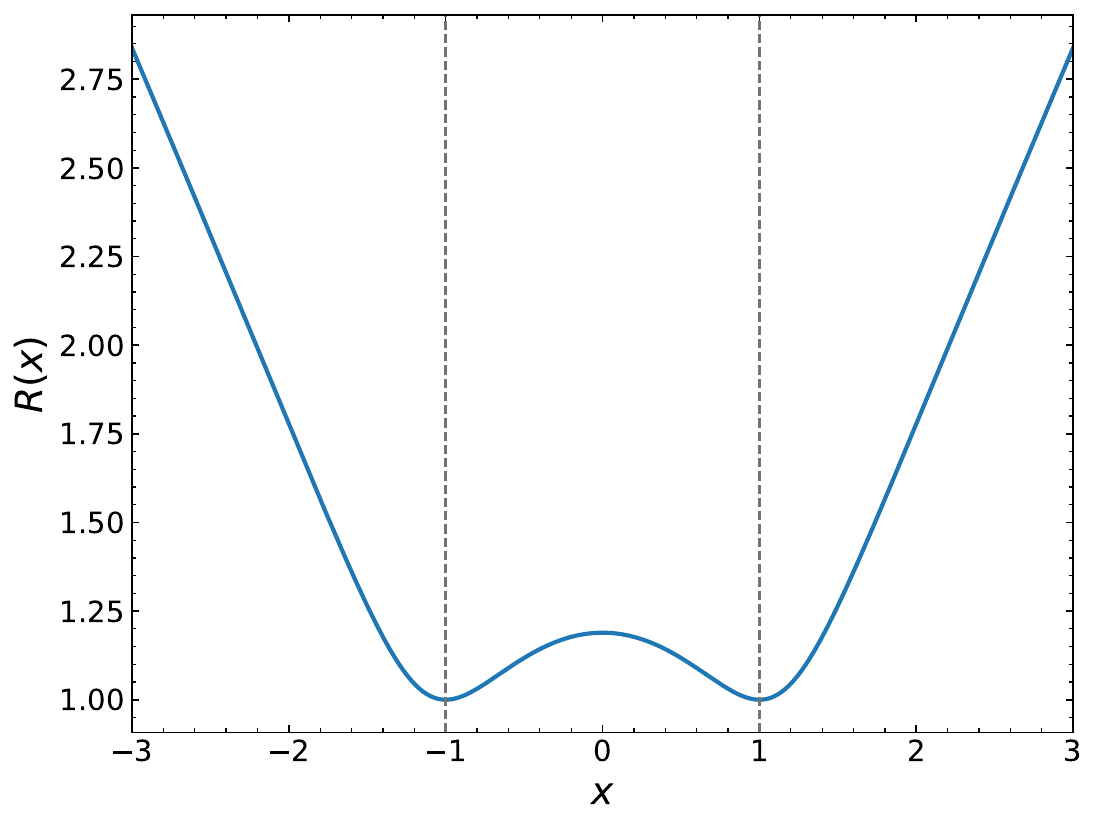}
  \caption{}
  \label{fig:R_profile}
\end{subfigure}
\caption{\justifying Velocity and geometry profiles.
Here we take $a=1$ and $R_{\min}=1$.
(a) Velocity profile $v(x)$ with $c_{\rm s}=1/\sqrt{3}$;
(b) Profile of $R(x)$.}
\label{fig:vR_profile}
\end{figure}

For this choice of $R(x)$ the velocity profile can be written explicitly. Since
\begin{equation}
v(1-v^2) = \frac{2}{3\sqrt{3}}\, \frac{R_{\min}^2} {\sqrt{(x^2-a^2)^2+R_{\min}^4}}.
\end{equation}
The smooth black-hole--white-hole branch is
\begin{equation}
v(x)  = \frac{2}{\sqrt{3}} \sin\!\left[ \frac{\pi}{6}-\frac{1}{3}\tan^{-1}\!\left(\frac{x^2-a^2}{R_{\min}^2}\right)\right].
\end{equation}
It is subsonic for $|x|>a$, supersonic for $|x|<a$, and satisfies
\begin{equation}
v(\pm a)=\frac{1}{\sqrt{3}}, \qquad v(x)\simeq \frac{2R_{\min}^2}{3\sqrt{3}\,x^2} \quad (|x|\rightarrow\infty).
\end{equation}
The profiles $v(x)$ and $R(x)$ are shown in Figs.~\ref{fig:v_profile} and \ref{fig:R_profile}.

The local fluid temperature follows from Eq.~\eqref{eq:bernoulli-flat}. It decreases toward the throats and is largest at the asymptotic ends,
\begin{equation}
 T_{\rm H}(x)=T_*\sqrt{1-v^2(x)},\qquad T_{\rm H}(\pm a)=T_*\sqrt{\frac{2}{3}}, \qquad T_{\rm H}(\pm\infty)=T_*.
 \label{eq:T-profile}
\end{equation}

For an isentropic, barotropic relativistic fluid undergoing potential flow, the linearized velocity potential perturbation propagates in the acoustic metric of Ref.~\cite{geHolographicInterpretationAcoustic2015a}. The flow velocity  \eqref{eq:velocity} satisfies the required condition $d(T_{\rm H}u)=0$, so the velocity potential exists. At the AdS boundary it is, up to a positive conformal factor,
\begin{equation}
 \cG_{\mu\nu}=\Omega^2\left(-c_{\rm s}^2u_\mu u_\nu+P_{\mu\nu}\right)=\Omega^2\left(g_{{\rm B}\mu\nu}+(1-c_{\rm s}^2)u_\mu u_\nu\right),
\end{equation}
where the conformal factor is $\Omega^2(T_{\rm H})=C T_{\rm H}^2$, with $C>0$ a constant. For the flow \eqref{eq:velocity} on the boundary metric \eqref{eq:warped-boundary} this gives the acoustic line element in the lab frame,
\begin{equation}
 d s_{\mathrm{ac}}^2=\Omega^2\Bigl(-\gamma^2(c_{\rm s}^2-v^2)d t^2-2(1-c_{\rm s}^2)\gamma^2v\,d t\,d x +\left(1+(1-c_{\rm s}^2)\gamma^2v^2\right)d x^2+R^2(x)d\Sigma_{2,\kappa}^2\Bigr),
\end{equation}
whose mixed term can be removed by the diagonal acoustic time $d\tau=d t+(1-c_{\rm s}^2)v\,(c_{\rm s}^2-v^2)^{-1}d x$, leaving
\begin{equation}
 d s_{\mathrm{ac}}^2=\Omega^2\left(-\gamma^2(c_{\rm s}^2-v^2)d\tau^2
 +\frac{c_{\rm s}^2}{\gamma^2(c_{\rm s}^2-v^2)}d x^2+R^2(x)d\Sigma_{2,\kappa}^2\right).
\end{equation}
The acoustic horizons are the sonic points $v^2(x_{\rm h})=c_{\rm s}^2$, that is, the minima of the warp factor,
\begin{equation}
 x_{\rm h}^{\mathrm{BH}}=-a,\qquad x_{\rm h}^{\mathrm{WH}}=+a.
\end{equation}

At the AdS boundary, Eq.~(63) of Ref.~\cite{geHolographicInterpretationAcoustic2015a} gives $\alpha_\infty^2=1-c_{\rm s}^2=2/3$. Since $u_x=\gamma v$ and $\partial_x(\gamma v)=\gamma^3v'$, evaluation at $v=c_{\rm s}$ gives the acoustic Hawking temperature of the acoustic black hole 
\begin{equation}
 T_{\mathrm{ac}}(x_{\rm h}) =\frac{3}{4\pi}|v'(x_{\rm h})|, 
\end{equation}
so that Eqs.~\eqref{eq:R-properties} and \eqref{eq:RA-horizon-slopes} give the same positive temperature magnitude at the two horizons,
\begin{equation}
 T_{\mathrm{ac}}^{\mathrm{BH}} =T_{\mathrm{ac}}^{\mathrm{WH}}=\frac{a}{2\pi R_{\min}^2}.
\end{equation}
Their signed surface gravities have opposite signs, as required by their black hole and white hole orientations. Finally, we obtain the following relation between the Hawking temperature of the bulk AdS black hole and the corresponding acoustic Hawking temperature of the boundary acoustic black hole~\cite{geHolographicInterpretationAcoustic2015a}:
\begin{equation}
\left|\partial_x\log T_{\rm H}\right|_{x_{\rm {\rm h}}}=\gamma_{\rm h}^2v_{\rm h}|v'_{\rm h}|=2\pi c_{\rm s}T_{\rm ac}.
\end{equation}

\subsection{Entanglement entropy of a small strip}

The entanglement entropy of a small strip in the dual dumb hole follows from the same first order method as in the previous sections. We consider a strip centered at an arbitrary position $x_c$ and isolate the contribution of the gradient terms, treating the background as a uniformly boosted black brane. This requires the scale hierarchy,
\begin{equation}
     \ell \ll \zeta_c \ll L_{\rm hydro}
\end{equation}
where $L_{\rm hydro}$ is the characteristic length scale over which the background fields $T_{\rm H}$, $v$ and $R$ vary, and $\zeta_c$ is the inverse temperature parameter at the strip center. Explicit corrections associated with the curvature of the boundary metric enter beyond the first derivative order retained here. We therefore additionally require the local curvature scales to be long compared with the thermal scale.

In the frame where the locally uniform reference brane is at rest, the equal-time separation of the strip endpoints becomes
\begin{align}
\Delta \tilde{x} = \gamma_c \ell,\qquad\Delta \tilde{t} = -\gamma_c v_c \ell,\qquad \gamma_c = (1-v_c^2)^{-1/2},
\label{eq:boosted-strip-data}
\end{align}
Here $\tilde x=\gamma_c(x-v_ct)$ and $\tilde t=\gamma_c(t-v_cx)$ are coordinates in the rest frame of the reference brane. 
Therefore, we can use the formulas derived in the previous section for the background extremal surface and its perturbations.
Writing the extremal surface as $\Sigma_{(0)}=\{( X(\rho),T(\rho))\}$, the area functional is
\begin{align}
{\cal L}_0  =  \frac{a(\rho)}{\rho^3}\sqrt{W(\rho)},
\label{eq:L0-dumbhole}
\end{align}
with
\begin{align}
a(\rho)=1+\chi(\rho),\qquad c(\rho)=\frac{(1-\chi(\rho))^2}{1+\chi(\rho)}, \qquad W(\rho)=1+a(\rho){X}^{\prime 2}-c(\rho){T}^{\prime 2} .
\end{align}
Since Eq.~\eqref{eq:L0-dumbhole} does not depend explicitly on $ X$ or $ T$, there are two conserved momenta,
\begin{align}
P= \frac{a^2 {X}'}{\rho^3 \sqrt{W}}, \qquad E=\frac{ac{T}'}{\rho^3\sqrt{W}},
\end{align}
in terms of which the profile and the turning point are determined by
\begin{align}
{X}'=\frac{P\rho^3}{a^2}\sqrt{W},\qquad {T}'=\frac{E\rho^3}{ac}\sqrt{W},\qquad W(\rho)=\left(1-\frac{P^2\rho^6}{a(\rho)^3}+\frac{E^2\rho^6}{a(\rho)^2c(\rho)}\right)^{-1}.
\end{align}
The function $W$ diverges at the turning point $\rho_*$. The endpoint separations in Eq.~\eqref{eq:boosted-strip-data} give the half strip constraints
\begin{align}
    \frac{\gamma_c \ell}{2} & = \int_0^{\rho_*} d\rho \frac{P \rho^3\sqrt{W}}{a^2}, \\
    -\frac{\gamma_c v_c\ell}{2} & =\int_0^{\rho_*} d\rho \frac{E \rho^3\sqrt{W}}{a c }.
\end{align}
The first order correction to the entanglement entropy follows by the same method as in the previous sections and, since the transverse directions are unaffected by the boost, is proportional to the transverse area $L^2$ of the strip,
\begin{align}
     {\cal A}_{(1)} &= L^2 \int_0^{\rho_*} \frac{d\rho {\cal K}_{\rm FG}\sqrt{W}}{\rho}\left(2\sigma_\perp+\frac{P^2\rho^6}{a^3}\sigma_\parallel\right) \cr
             &= -L^2 \sigma_\parallel \int_0^{\rho_*} \frac{d\rho {\cal K}_{\rm FG}\sqrt{W}}{\rho} \left(1-\frac{P^2\rho^6}{a^3}\right),
\end{align}
where the second line uses the tracelessness of the longitudinal and transverse shear components, $2\sigma_\perp=-\sigma_\parallel$, as in the sound-mode calculation. The zeroth order ideal fluid background also contains terms linear in \(x-x_c\) when expanded about the strip center. These terms do not contribute to the area at first order, since they are odd under reflection about \(x_c\) and the two symmetric HRT branches contribute with opposite signs.

For our case, the longitudinal shear component is
\begin{align}
   \sigma_\parallel = \frac{2}{3} \left(\gamma^3v'-\gamma v \frac{R'}{R}\right),
   \label{eq:sigma-parallel}
\end{align}
and at the acoustic horizon, where $v_{\rm h}=\frac{1}{\sqrt{3}}, \gamma_{\rm h}=\sqrt{\frac{3}{2}}, R_{\rm h}'=0$, it reduces to
\begin{align}
    \sigma_\parallel (x_{\rm h}) = \frac{2}{3} \gamma_{\rm h}^3 v_{\rm h}' =\gamma_{\rm h} v_{\rm h}' .
    \label{eq:sigma-horizon}
\end{align}
For a narrow strip centered at the acoustic horizon, $x_c=x_{\rm h}$, the leading gradient correction is
\begin{align}
    \delta S_{\rm h}  = \frac{B\left(\frac{1}{3},\frac{1}{2}\right)L^2 \rho_*^2}{120G_5\zeta_{\rm h}^3}\,\sigma_\parallel(x_{\rm h}), 
    \label{eq:dSh-geom}
\end{align}
while the zeroth order entanglement entropy is
\begin{align}
    S_{{\rm h}}^{(0)}=\frac{L^2}{4G_5\epsilon_{\rm uv}^2}-\frac{B\left(\frac{2}{3},\frac{1}{2}\right)^3L^2}{216 G_5 \ell^2}+\frac{3B\left(\frac{1}{3},\frac{1}{2}\right)L^2}{10 G_5 B\left(\frac{2}{3},\frac{1}{2}\right)^2 \zeta_{\rm h}^4} \ell^2+\cdots.
    \label{eq:S0-dumbhole}
\end{align}

We then compare the gradient contribution $\delta S_{\rm h}$ with the leading ideal-fluid thermal correction $\delta S_{{\rm h}}^{(0)}$, which is the term proportional to $\ell^2$ in Eq.~\eqref{eq:S0-dumbhole}. Their ratio is
\begin{align}
    \frac{\delta S_{\rm h}}{\delta S_{{\rm h}}^{(0)}} = \frac{\zeta_{\rm h}\gamma_{\rm h} v'_{\rm h}}{4}
\end{align}
Using $T_{\rm ac}=3|v'_{\rm h}|/(4\pi)$ and the local fluid temperature $T_{\rm H}=1/(\pi\zeta_{\rm h})$, equal to the Hawking temperature of the locally uniform reference black brane, we obtain
\begin{align}
     \frac{\delta S_{\rm h}}{\delta S_{{\rm h}}^{(0)}}  = \pm\frac{1}{\sqrt{6}}\frac{T_{\rm ac}}{T_{\rm H}},
     \label{eq:ratio-Tac}
\end{align}
with the upper (lower) sign corresponding to the acoustic black hole (white hole) horizon. The sign difference originates from the signed velocity gradient $v_{\rm h}'$, whereas $T_{\rm ac}$ depends on its absolute value. The proportionality between the gradient to thermal ratio and $T_{\rm ac}/T_{\rm H}$ reflects the near boundary fluid/gravity structure, which indicates the connection between the first law of the bulk AdS black brane and the first law of the boundary fluid, namely $\sqrt{6}T_{\rm H}\delta S_{\rm h}=\pm T_{\rm ac}\delta S_{{\rm h}}^{(0)}$. The numerical coefficient in Eq.~\eqref{eq:ratio-Tac} is specific to the four-dimensional boundary fluid considered here. Since the derivative expansion requires $|\nabla u|/T\ll1$, this ratio is parametrically small within the regime of validity of fluid/gravity duality. 

Moreover, the same ratio follows independently from the entanglement-thermodynamic relation
\begin{equation}
\delta S_A = \frac{V_A}{T_E} \left(\delta \langle T_{tt}\rangle - \frac{3}{5}\delta \langle T_{xx}\rangle \right),
\end{equation}
where $V_A = L^2 \ell$ is the boundary volume of the strip and $T_E$ is the effective entanglement temperature of the subsystem, that is, the inverse length scale set by the strip width. The relevant boundary stress tensor expectation value includes both the ideal thermal contribution and the viscous correction,
\begin{equation}
\delta \langle T_{\mu\nu}\rangle =   \frac{1}{16\pi G_5 \zeta^4} \left( \eta_{\mu\nu} + 4 u_\mu u_\nu \right) -\frac{1}{8\pi G_5\zeta^3} \sigma_{\mu\nu},
\end{equation}
here written relative to the static vacuum, so that the bracket contains both the thermal and the gradient response. More explicitly,
\begin{align}
\delta S^{(0)}_{{\rm h}} =  \frac{V_A}{5\pi T_E G_5 \zeta_{\rm h}^4},\qquad \delta S_{\rm h} = \frac{V_A}{20\pi T_E G_5\zeta_{\rm h}^3}\gamma_{\rm h} v'_{\rm h},
\end{align}
which reproduces the same ratio. This scaling follows from the relative factor of $\zeta_{\rm h}$ between the viscous and ideal stress tensors, together with the horizon relation $\sigma_\parallel(x_{\rm h})\propto v_{\rm h}'\propto T_{\rm ac}$.

\section{Conclusion and discussion}
\label{sec:conclusion}
In this paper, we studied the response of holographic entanglement to slowly varying flows in strongly coupled plasmas. The analysis was carried out in a joint expansion in the perturbation amplitude and the hydrodynamic gradients. Two settings were considered: sound modes in a static background and stationary flows with acoustic horizons. In the first case, we computed the entanglement entropy of a finite strip and the mutual information between two strips. In the second, we used narrow strips to probe the entanglement signature of acoustic horizons.

We first revisited the apparent UV divergence in the first order gradient correction. The $1/\epsilon_{\rm uv}$ term reported in \cite{bhattacharyaHolographicEntanglementEntropy2023a} does not represent a physical divergence of the entanglement entropy when the physical UV regulator is held fixed. It arises from keeping the value of the radial cutoff fixed when transforming between EF and FG coordinates, rather than transforming the cutoff surface consistently. The pure gauge contribution from the metric perturbation is cancelled pointwise by the change in the leading area-law term induced by the corresponding shift of the cutoff surface. Thus, with a fixed FG cutoff $\rho=\epsilon_{\rm uv}$, the first order gradient correction is finite. The cancellation is local and does not rely on the strip geometry, so the same argument applies to more general entangling regions.

For sound modes, the small-width scaling of the entanglement correction agrees with the entanglement first law and indicates that the correction probes the viscous stress of the fluid rather than additional ultraviolet degrees of freedom. For wider strips, the turning point approaches the horizon, and the first order FG gradient expansion becomes nonuniform in the strict large width limit. The leading ideal-fluid contribution approaches a thermal volume law, with spatial averaging described by the factor $\sin(k\ell/2)/(k\ell/2)$. For two strips, the sound wave periodically shifts the connected–disconnected transition of the mutual information, so that the entanglement wedge repeatedly changes topology. The oscillation frequency and damping rate of this shift are inherited directly from the sound mode, making the transition sensitive to both the speed of sound and the shear viscosity. 

The second setup concerns stationary transonic flow. On a flat boundary, a one-dimensional neutral flow cannot cross the sound speed smoothly. The double-throat geometry considered here contains an acoustic black-hole horizon and an acoustic white-hole horizon, with the same acoustic Hawking temperature. For a narrow strip, the first order gradient correction is controlled by the shear at the horizon, $\sigma_\parallel=\gamma_{\rm h} v_{\rm h}'$, and its ratio to the leading thermal correction is proportional to $T_{\rm ac}/T_{\rm H}$, which indicates the connection between the first law of the bulk AdS black brane and that of the boundary fluid. The acoustic Hawking temperature therefore enters the entanglement response through the classical gradient structure of the flow, without requiring a quantized phonon field or Hawking-like emission. Since $|\nabla u|/T_{\rm H}\ll1$, this contribution remains parametrically subleading.

Our results are limited to linear perturbations and first order hydrodynamic gradients. At second order, hydrodynamic transport coefficients enter together with second order corrections to the bulk metric, while the first order cancellation between gauge terms and regulator shifts may mix with genuine second order variations of the extremal surface. It would therefore be useful to determine whether the UV structure remains similarly organized at higher order, and whether different second order transport coefficients can be separated through entanglement observables. Several extensions are natural. For example, finite amplitude perturbations would probe the nonlinear entanglement response and the persistence of the oscillatory mutual information transition. Other nonlocal observables, including holographic complexity and R\'enyi entropy, could provide independent probes of the same flow structure. Finally, extending the analysis to higher curvature gravity, charged plasmas, and nonconformal backgrounds would test which features rely on conformal symmetry, curvature corrections or charge neutrality.

\section*{Acknowledgements}
This work was supported by the National Natural Science Foundation
of China (No.~12475069) and the Guangdong Basic and Applied Basic Research Foundation (No.~2025A1515011321).


\appendix

\section{The Fefferman--Graham map}
\label{sec:A}

We construct the coordinate transformation from ingoing Eddington--Finkelstein coordinates to Fefferman--Graham coordinates to first order in the hydrodynamic derivative expansion.

Treating $u^\mu$ and $\zeta$ as constants, we take the zeroth order
coordinate transformation to be
\begin{align}
    z &= s(\rho), \\
    x^\mu &= X^\mu-\mathcal{K}(s(\rho))u^\mu .
\end{align}
The metric then becomes
\begin{align}
ds^2
=
\frac{1}{s^2}\Bigg(
&-f(s)\big(u_\mu dX^\mu\big)^2+P_{\mu\nu}dX^\mu dX^\nu+2\left(s'-f(s)\frac{d\mathcal{K}}{d\rho}\right)u_\mu dX^\mu\,d\rho
\nonumber\\
&+\left(2s'\frac{d\mathcal{K}}{d\rho}-f(s)\left(\frac{d\mathcal{K}}{d\rho}\right)^2\right)d\rho^2
\Bigg).
\end{align}
Imposing the FG gauge conditions
\begin{equation}
    g_{\rho\mu}=0,
    \qquad
    g_{\rho\rho}=\frac{1}{\rho^2},
\end{equation}
gives
\begin{align}
    \frac{d\mathcal{K}}{d\rho}&=\frac{s'(\rho)}{f(s)},\;\; \frac{s'(\rho)}{s(\rho)}=\frac{\sqrt{f(s)}}{\rho}.
\end{align}
The solution is
\begin{equation}
    s(\rho)=\frac{\rho}{\sqrt{1+\dfrac{\rho^4}{4\zeta^4}}}=\frac{\rho}{\sqrt{1+\chi}},\qquad\chi\equiv\frac{\rho^4}{4\zeta^4},
\end{equation}
for which
\begin{equation}
    f(s)=1-\frac{s^4}{\zeta^4}=\left(\frac{1-\chi}{1+\chi}\right)^2.
\end{equation}
Furthermore,
\begin{align}
    \mathcal{K}(s)&=\int_0^s\frac{dz}{f(z)}=\frac{\zeta}{4}\log\left(\frac{\zeta+s}{\zeta-s}\right)+\frac{\zeta}{2}\tan^{-1}\left(\frac{s}{\zeta}\right).
\end{align}

At first derivative order, we use the ansatz
\begin{align}
    z&=s(\rho)\big(1+C(s)\theta\big),\label{eq:z_first_order}
    \\
    x^\mu&=X^\mu-\mathcal{K}(s)u^\mu+\mathcal{X}_a(s)a^\mu+\frac{1}{3}\mathcal{X}_\theta(s)\theta u^\mu ,
    \label{eq:x_first_order}
\end{align}
where
\begin{equation}
    \theta\equiv\partial_\mu u^\mu,\qquad a^\mu\equiv u^\nu\partial_\nu u^\mu.
\end{equation}
The zeroth order fluid equations imply
\begin{equation}
    \partial_\mu\log\zeta=a_\mu-\frac{\theta}{3}u_\mu,\qquad D\log\zeta=\frac{\theta}{3},
\end{equation}
with $D\equiv u^\mu\partial_\mu$.

Since
\begin{align}
    \zeta(x)&=\zeta(X)-{\cal K} u^\mu \partial_\mu \zeta(X)+\mathcal{O}(\partial^2) \cr
            &=\zeta(X)\left(1-\frac{\mathcal{K}(s)}{3}\theta\right)+\mathcal{O}(\partial^2),
\end{align}
the first order correction to the $\rho\rho$ component can be written as
\begin{equation}
g_{\rho\rho}^{[1]}=\frac{\theta}{\rho^2}\left[2s\frac{d}{ds}\left(C+\frac{\mathcal{K}}{3}\right)-\frac{\partial\ln f}{\partial\ln s}\left(C+\frac{\mathcal{K}}{3}\right)\right].
\end{equation}

The correction to the $\rho\mu$ component is
\begin{equation}
    g_{\rho\mu}^{[1]} = \frac{{s(\rho)'}}{s(\rho)^2} \left[ \left(\mathcal{X}'_a-\frac{s}{\sqrt{f}}-\frac{\cal K}{f} \right)a_\mu + \frac{1}{3}\left(f \mathcal{X}_\theta'-{\cal K}+\frac{s}{\sqrt{f}}\right)\theta u_\mu \right]
\end{equation}
The condition $g_{\rho\rho}=\rho^{-2}$ therefore gives
\begin{equation}
    C(s)=-\frac{\mathcal{K}(s)}{3},
\end{equation}
where the integration constant has been fixed by the asymptotic
boundary condition. Hence
\begin{equation}
    z(\rho,X)=s(\rho)\left(1-\frac{\mathcal{K}(s)}{3}\theta\right)+O(\partial^2).
\end{equation}

The remaining FG condition, $g_{\rho\mu}=0$, yields
\begin{align}
    \frac{d\mathcal{X}_a}{ds}&=\frac{s}{\sqrt{f(s)}}+\frac{\mathcal{K}(s)}{f(s)},\;\;\frac{d\mathcal{X}_\theta}{ds}=\frac{\mathcal{K}(s)}{f(s)}-\frac{s}{f(s)^{3/2}}.
\end{align}
Using
\begin{equation}
    \frac{d\mathcal{K}}{ds}=\frac{1}{f(s)},
\end{equation}
and choosing the integration constants such that the first order
corrections vanish at the asymptotic boundary, we obtain
\begin{align}
    \mathcal{X}_a(s)&=\frac{1}{2}\mathcal{K}(s)^2+\frac{\zeta^2}{2}\sin^{-1}\left(\frac{s^2}{\zeta^2}\right),\;\;
    \mathcal{X}_\theta(s)=\frac{1}{2}\mathcal{K}(s)^2-\frac{s^2}{2\sqrt{f(s)}}.
\end{align}

Thus, to first order in derivatives, the FG map is
\begin{align}
    z&=s(\rho)\left(1-\frac{\mathcal{K}(s)}{3}\theta\right)+O(\partial^2),
    \\
    x^\mu&=X^\mu-\mathcal{K}(s)u^\mu+\mathcal{X}_a(s)a^\mu+\frac{\mathcal{X}_\theta(s)}{3}\theta u^\mu+O(\partial^2).
\end{align}





\end{document}